\documentclass[journal]{IEEEtran}
\usepackage{graphicx}
\usepackage{svg}
\svgpath{{./}}
\usepackage[caption=false,font=footnotesize,labelformat=simple]{subfig}
\usepackage{booktabs}
\usepackage{stfloats}
\usepackage{amsmath,amsfonts}
\usepackage{amsthm}
\newtheorem{theorem}{Theorem}
\newtheorem{remark}{Remark}
\newtheorem{proposition}{Proposition}
\newtheorem{lemma}{Lemma}
\newtheorem{corollary}{Corollary}
\usepackage{acronym}
\input{AcronymsListFinal}
\acrodef{NF}{near-field}
\acrodef{FF}{far-field}
\usepackage{bm}
\usepackage{algorithm}
\usepackage{algpseudocode}
\usepackage{array}
\usepackage{cite}
\usepackage{textcomp}

\makeatletter
\newcommand\blfootnote[1]{%
  \begingroup
  \renewcommand\thefootnote{}\footnotetext{#1}%
  \addtocounter{footnote}{-1}%
  \endgroup
}
\makeatother

\usepackage{xcolor}

\usepackage{tabularx}
\usepackage{amssymb}
\usepackage{xcolor}
\usepackage{makecell}
\usepackage{balance}

\usepackage{url}
\usepackage{verbatim}
\usepackage{multirow}
\usepackage{soul}
\usepackage{pifont}

\usepackage{comment}
\providecolor{added}{rgb}{0,0,1}
\providecolor{deleted}{rgb}{1,0,0}
\newcommand{\kR}{K_{\mathrm{R}}} % Rician factor (was kappa)
\begin{document}
\bstctlcite{IEEEexample:BSTcontrol}
\title{Dual-Cluster Architecture for ISAC
in Cell-Free XL-MIMO: Simultaneous Near-Field and Far-Field Exploitation}

\author{\IEEEauthorblockN{Muhammad Hamza Jehangir, Nayyab Nazar, Ahmed Naeem, Zinat Behdad, Cicek Cavdar,\\ Hüseyin Arslan~\IEEEmembership{Fellow,~IEEE}}
\thanks{M. H. Jehangir, and A. Naeem are with the with the School of Electrical Engineering and Computer Science, National University of Sciences and Technology, Islamabad 44000, Pakistan (e-mail: mjehangir.bee23seecs@seecs.edu.pk, ahmed.naeem@seecs.edu.pk).}
\thanks{N. Nazar is with the department of instrumentation and control Engineering, Fatima Fertilizer Company Limited, Lahore, Pakistan (e-mail:\ {nayab.nazar@fatima-group.com})}
\thanks{Z. Behdad, and C. Cavdar are with the Department of Communication Systems, KTH Royal Institute of Technology, Stockholm, Sweden (e-mail: zinatb@kth.se, cavdar@kth.se)}
\thanks{H. Arslan is with the Department of Electrical and Electronics
Engineering, Istanbul Medipol University, Istanbul, 34810, Turkey (email: huseyinarslan@medipol.edu.tr).}
}

\maketitle

%=====================================================================
%  PART 1 --- ABSTRACT AND KEYWORDS
% =====================================================================
\begin{abstract}
Sixth-generation networks must deliver high-rate data and precise
sensing from the same infrastructure. Exploiting the near-field (NF)
and the far-field (FF) jointly gives both services an additional
degree of freedom, and cell-free networks make the regime itself a
design choice. Each access point (AP) sees a user in its FF,
but a cluster of phase-synchronized APs acts as a virtual extremely
large array that places the same user in a \emph{cumulative} NF.
Building on this, we propose a dual-cluster integrated sensing and
communication (ISAC) framework in which each user is served by a
communication cluster nested in a sensing cluster, both fed by one
uplink pilot. The two clusters are sized by the user's rate and
accuracy requirements, therefore their regimes follow the requirements: a
sensing-critical user obtains a wide sensing cluster in the cumulative
NF around a compact FF communication cluster, whereas for a
rate-critical user the two nearly coincide. We derive the spectral
efficiency (SE) and the position error bound in closed form under
imperfect synchronization, and we develop a low-complexity association
algorithm that seeks to maximize the total SE subject to both
requirements, flagging the users for which they cannot be met. The
analysis reveals that the SE gain of an added AP fades quickly, while
each AP's sensing information is capped by multipath and
synchronization issues. Once the APs saturate, accuracy follows a simple law
in the effective number of well-spread APs, which gives a necessary
cluster size, the sensing outage, and the pilot and fronthaul
trade-offs. Coherent clusters raise the position information by orders
of magnitude over non-coherent processing, and one short pilot serves
both services.
\end{abstract}

\acresetall

\section{Introduction}

\subsection{Background and Motivation}
\IEEEPARstart{S}{ixth-generation} (6G)\acused{6G} networks are expected to
provide high data-rate communication and accurate sensing from the same
infrastructure \cite{tataria2021what6g,liu2022isac}. Robots, extended
reality, and connected vehicles need both services at once, and a
separate sensing network would duplicate spectrum, hardware, and
signaling. Extremely large-scale multiple-input multiple-output
(XL-MIMO)\acused{XLMIMO} enlarges the antenna aperture
\cite{wang2024xlmimo,lu2024nfxlmimo}, and cell-free massive MIMO surrounds every
\ac{UE} with distributed \acp{AP} \cite{ngo2017cellfree,demir2021cellfree};
together they offer the spatial resources that both services need.
Beyond the Rayleigh distance $2D^2/\lambda$ of an array with aperture
$D$ at wavelength $\lambda$, the wavefront is nearly planar and its
spatial pattern reveals the direction of the \ac{UE}, which is the
\ac{FF}; within it, the wavefront is curved and also reveals the range,
which is the \ac{NF} \cite{cui2023nfmimo,liu2023nftutorial}. The
\ac{NF} allows communication to focus beams in range and thus
separate \acp{UE} that share a direction
%let communication focus beams in range and separate \acp{UE} that share a direction
\cite{cui2023nfmimo,xie2025beamfocusing}, and enables joint
angle and range estimation for sensing
%lets sensing estimate angle and range together
\cite{yang2025nflocalization,li2024nfispac}. %, whereas
On the other hand, the \ac{FF} needs only plane-wave processing
of a few strong links for communication. Hence, both
services can gain from both propagation regimes, and exploiting them
is an additional degree of freedom; however, a single collocated array
fixes the regime of each \ac{UE} by its distance, not by its
requirements.
Cell-free network architectures provide a promising framework for
addressing this limitation. From the point of view of a single
\ac{AP}, a \ac{UE} is far enough that the arriving wave looks flat.
However, when the \ac{CPU} combines several \acp{AP} phase-coherently,
their different distances trace the curved wavefront that a single
\ac{AP} cannot see, and the group acts as one virtual array whose
aperture is the spread of the \acp{AP}
\cite{mylonopoulos2025los,mylonopoulos2025vela}. Therefore, the same
\ac{UE} is in the \ac{FF} of each \ac{AP} and in the \emph{cumulative}
\ac{NF} of the cluster. The two services value this differently: the
\ac{SE} is dominated by the few strongest links
\cite{buzzi2017usercentric,bjornson2020scalable}, whereas the sensing
accuracy grows with every well-spread \ac{AP}, because a wider cluster
bends the wavefront more. Each \ac{UE} is therefore served by two
nested clusters of the same \acp{AP}, designed to support distinct
sensing and communication functions. The sensing cluster exploits the
uplink pilot for high-resolution sensing in the cumulative \ac{NF},
while the communication cluster, which reuses the same pilot for
channel estimation, is selected for downlink data transmission over
\ac{FF} links. Both clusters are sized according to the \ac{QoS}
requirements of the \ac{UE}: a sensing-critical \ac{UE} obtains a wide
sensing cluster around a compact communication cluster, whereas for a
rate-critical \ac{UE} the two nearly coincide.
\subsection{Related Works}

User-centric cell-free designs serve each \ac{UE} by the \acp{AP} with
the strongest links \cite{ngo2017cellfree,buzzi2017usercentric,bjornson2020scalable,demir2021cellfree},
but their clusters target communication alone, and cell-free
localization has relied on received signal strength
\cite{he2026rsslcl}, which ignores the phase of the wavefront. \ac{NF}
propagation has entered cell-free channel models
\cite{xie2024nfcellfree} and enabled beam focusing even when each
\ac{AP} has only a few antennas \cite{xie2025beamfocusing}. The authors in \cite{mylonopoulos2025los,mylonopoulos2025vela} %Mylonopoulos \textit{et al.}
showed that coordinated \acp{AP}, each in its own \ac{FF}, form a
virtual extremely large array, and used it for channel estimation and
beamforming. %\cite{mylonopoulos2025los,mylonopoulos2025vela}.
Hybrid
\ac{NF}/\ac{FF} studies detect visibility regions \cite{ma2025hybrid}
and active users \cite{lei2025hybridactivity}, but treat the regime of
each link as a fact to be detected rather than a design choice.

\ac{NF} \ac{ISAC} and positioning have mainly been developed for a
single large array \cite{wang2023nfisac,li2024nfispac}. Cell-free
\ac{ISAC} is surveyed in \cite{galappaththige2026cfisac}, and its
\ac{NF} versions design beamforming with \ac{AP} clustering
\cite{zhang2025nfcfisac}, analyze rates and the \ac{CRB}
\cite{dassanayake2025nfisac}, and impose a \ac{CRB} constraint
\cite{son2026cfnfisac}, with the \ac{NF} created by a large array at
each \ac{AP}. Phase-coherent distributed arrays localize a
single antenna user \cite{fascista2024phasecoherent}, and the accuracy
of different coherence levels has been quantified
\cite{deutschmann2026coherent}, without serving the user with data.
Closest to our work, \cite{meng2025cooperative} proposes a \ac{BS} clustering approach for cooperative
sensing and communication. However, it senses
passive targets non-coherently in the \ac{FF}, and its two clusters are
formed independently. As Table~\ref{tab:related} summarizes, no prior
work uses the cumulative \ac{NF} of compact \acp{AP} to locate a
\ac{UE} while serving it in the \ac{FF}, nor selects the regime through
the cluster size.

\begin{table}[t]
\centering
\caption{Comparison With Related Works}
\label{tab:related}
\footnotesize
\setlength{\tabcolsep}{3pt}
\begin{tabular}{lcccccc}
\hline
Ref. & \makecell{Distr.\\APs} & Comm. & Sensing
     & \makecell{Cumul.\\NF} & \makecell{AP\\cluster.}
     & \makecell{Regime\\selection} \\
\hline
\cite{bjornson2020scalable}      & \checkmark & \checkmark & $\times$   & $\times$   & \checkmark & $\times$ \\
\cite{he2026rsslcl}              & \checkmark & $\times$   & \checkmark & $\times$   & $\times$   & $\times$ \\
\cite{mylonopoulos2025los}       & \checkmark & \checkmark & $\times$   & \checkmark & \checkmark & $\times$ \\
\cite{ma2025hybrid}              & \checkmark & \checkmark & $\times$   & $\times$   & $\times$   & $\times$ \\
\cite{li2024nfispac}             & $\times$   & \checkmark & \checkmark & $\times$   & $\times$   & $\times$ \\
\cite{dassanayake2025nfisac}     & \checkmark & \checkmark & \checkmark & $\times$   & $\times$   & $\times$ \\
\cite{son2026cfnfisac}           & \checkmark & \checkmark & \checkmark & $\times$   & $\times$   & $\times$ \\
\cite{fascista2024phasecoherent} & \checkmark & $\times$   & \checkmark & \checkmark & $\times$   & $\times$ \\
\cite{meng2025cooperative}        & \checkmark & \checkmark & \checkmark & $\times$   & \checkmark & $\times$ \\
This work                        & \checkmark & \checkmark & \checkmark & \checkmark & \checkmark & \checkmark \\
\hline
\end{tabular}
\end{table}

\subsection{Contributions}
The aforementioned studies in the literature lag in jointly exploiting cumulative \ac{NF} propagation for localization and \ac{FF} propagation for communication within a unified dual-cluster framework. Moreover, the joint consideration of user association, synchronization imperfections, and resource constraints in satisfying communication and localization requirements remains insufficiently explored. To address these gaps, this paper makes the following main contributions:

 \begin{itemize}
    \item We propose a dual-cluster cell-free \ac{XLMIMO} design in which each \ac{UE} is localized by a large cluster in its cumulative \ac{NF} and served by a small nested cluster in its \ac{FF}, both fed by one uplink pilot.

    \item We derive the closed-form expression of \ac{SE} of the communication cluster and the position error bound of the localization cluster under imperfect synchronization.

    \item We formulate a \ac{QoS}-aware problem that maximizes the total \ac{SE} subject to the data rate and sensing accuracy requirements of each \ac{UE} and to load, fronthaul, and power limits, and address it with a low-complexity heuristic that identifies
\acp{UE} whose QoS targets remain unmet by the constructed association.

    \item We prove that the \ac{SE} gain of an added \ac{AP} fades quickly, whereas the localization information of each \ac{AP} is capped by multipath and synchronization; when the \acp{AP} saturate, the accuracy follows a closed-form law in the effective number of well-spread \acp{AP}, which yields a necessary cluster size, the localization outage, and the pilot and fronthaul trade-offs.
\end{itemize}

\blfootnote{\textit{Notation:} Boldface lowercase and uppercase letters denote
vectors and matrices; $(\cdot)^{T}$, $(\cdot)^{H}$, $(\cdot)^{*}$,
$\mathrm{tr}(\cdot)$, $\det(\cdot)$, $\mathrm{Re}\{\cdot\}$,
$\mathbb{E}\{\cdot\}$, and $\|\cdot\|$ denote the transpose, conjugate
transpose, conjugate, trace, determinant, real part, expectation, and
Euclidean norm, respectively. $\mathcal{CN}(\mathbf{0},\mathbf{Q})$ is the
circularly symmetric complex Gaussian distribution with covariance
$\mathbf{Q}$, $\mathbf{A}\succeq\mathbf{B}$ means that
$\mathbf{A}-\mathbf{B}$ is positive semidefinite, $|\mathcal{S}|$ is the
cardinality of a set $\mathcal{S}$, and $\lceil\cdot\rceil$ denotes the
ceiling function.}

\section{System Model}
\label{sec:system}

\begin{figure*}[t]
\centering
\includegraphics[width=\textwidth]{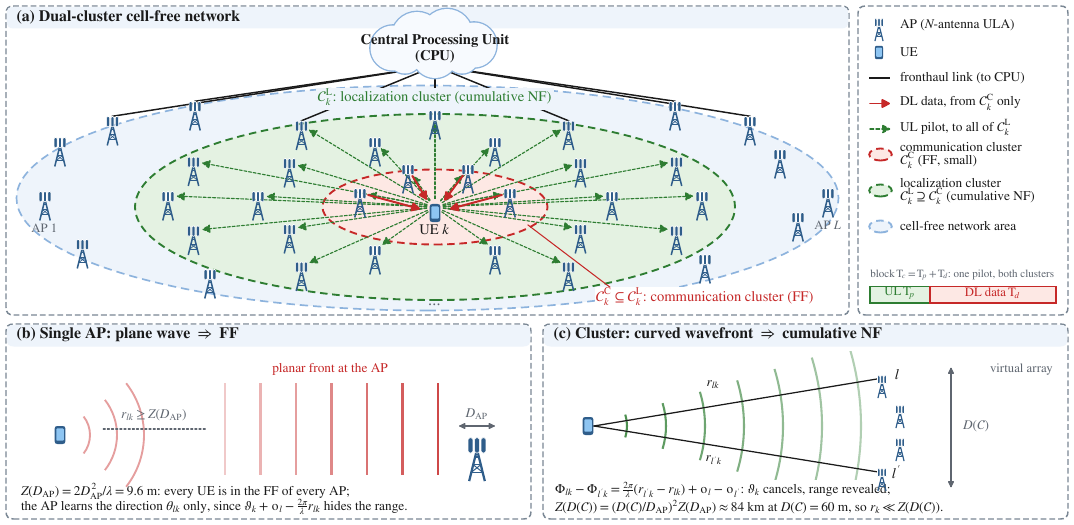}
\caption{System model. (a) A large localization cluster
$\mathcal{C}_k^{\mathrm{L}}$ observes the positioning-critical \ac{UE}
$k$ in its cumulative \ac{NF}, while a small nested communication
cluster $\mathcal{C}_k^{\mathrm{C}}\subseteq\mathcal{C}_k^{\mathrm{L}}$
serves it with \ac{FF} data. (b) Each compact \ac{AP} sees a plane wave
and learns only the direction. (c) Across a cluster, the wavefront is
curved, and the inter-\ac{AP} phase differences reveal the range. One
uplink pilot feeds both clusters in every coherence block.}
\label{fig:system}
\end{figure*}

We consider a cell-free network in which $L$ compact \acp{AP} are
located uniformly at random over a two-dimensional area and
connected through fronthaul links to a \ac{CPU}, as shown in
Fig.~\ref{fig:system}. The network serves $K$ single-antenna \acp{UE},
indexed by $\mathcal{K}=\{1,\dots,K\}$, with two services: the
\emph{communication} service delivers downlink data to each \ac{UE},
and the \emph{localization} service estimates the unknown position
$\mathbf{u}_k\in\mathbb{R}^2$ of each \ac{UE} $k$ from its uplink
pilot. The \acp{UE} are static within a coherence block, and the
transmission is narrowband, so position information is carried by the
carrier phase. Communication needs the strong links of the few nearest \acp{AP}
\cite{buzzi2017usercentric,bjornson2020scalable}, whereas localization
needs \acp{AP} that view the \ac{UE} from far apart. Each \ac{UE} is
therefore served by a \emph{small} data cluster, in which every
\ac{AP} sees a flat wavefront (\ac{FF}), and a \emph{large}
localization cluster, across which the wavefront is curved
(cumulative \ac{NF}).

\subsection{Dual-Cluster Service}
\label{sec:architecture}

Each \ac{UE} $k$ is served by a communication cluster
$\mathcal{C}_k^{\mathrm{C}}$, which sends its downlink data, and a
localization cluster $\mathcal{C}_k^{\mathrm{L}}$, which listens to its
pilot. Membership is set by the binary association variables
$a_{lk}^{\mathrm{C}},a_{lk}^{\mathrm{L}}\in\{0,1\}$, which are the main design
variables of this paper, where $l\in\mathcal{L}=\{1,\dots,L\}$
\begin{equation}
\underbrace{\mathcal{C}_k^{\mathrm{C}}=\{l:a_{lk}^{\mathrm{C}}=1\}
\subseteq\mathcal{C}_k^{\mathrm{L}}=\{l:a_{lk}^{\mathrm{L}}=1\}}_{\text{nested clusters}},
\quad
\underbrace{|\mathcal{D}_l|\le U_{\max}}_{\text{AP load}},
\label{eq:clusters}
\end{equation}
where $\mathcal{D}_l=\{k:a_{lk}^{\mathrm{C}}=1\}$ and
$\mathcal{F}_l=\{k:a_{lk}^{\mathrm{L}}=1\}$ are the \acp{UE} to which
\ac{AP} $l$ sends data and for which it forwards pilots, and
$U_{\max}$ is the maximum number of \acp{UE} that one \ac{AP} can serve
with data, set by its $N$ antennas and its processing capability. Every
data \ac{AP} thus also helps to sense its \ac{UE}. The communication
cluster stays compact, as a few strong \acp{AP} meet the rate $R_k$,
while the sensing cluster grows until it meets the accuracy ${E}_k$,
widening its aperture
\begin{equation}
D(\mathcal{C})=\max_{l,l'\in\mathcal{C}}\|\mathbf{p}_l-\mathbf{p}_{l'}\|,
\label{eq:aperture}
\end{equation}
where $\mathbf{p}_l\in\mathbb{R}^2$ is the position of \ac{AP} $l$, and
$(R_k,{E}_k)$ is the \ac{QoS} profile of the \ac{UE}
(Section~\ref{sec:proposed}).

\subsection{Channel Model}
\label{sec:channel}

\subsubsection{Each AP Sees a Plane Wave}
Whether a wavefront appears flat or curved depends on aperture $D$
of the observing array relative to the distance $r$ of the source
\cite{cui2023nfmimo,lu2022elsurface}
\begin{equation}
\begin{cases}
\text{\acs{NF} (spherical)}, & r<Z(D),\\
\text{\acs{FF} (planar)}, & r\ge Z(D),
\end{cases}
\qquad
\underbrace{Z(D)\triangleq\frac{2D^2}{\lambda}}_{\text{Rayleigh distance}},
\label{eq:regimes}
\end{equation}
where $\lambda$ is the wavelength. Each \ac{AP} carries a \ac{ULA} of
$N$ antennas with spacing $d=\lambda/2$ along the unit axis
$\hat{\mathbf{e}}_l$. The position of the $n$-th antenna is then given as 
\begin{equation}
\mathbf{p}_{l,n}=\mathbf{p}_l+{b_n}d\,\hat{\mathbf{e}}_l,
\quad {b_n}=\frac{2n-N-1}{2},
%\quad \underbrace{D_{\mathrm{AP}}=(N-1)d}_{\text{AP aperture}}.
\label{eq:ula}
\end{equation}
and the \ac{AP} aperture is $D_{\mathrm{AP}}=(N-1)d$, which sets its
Rayleigh distance $Z(D_{\mathrm{AP}})$ in \eqref{eq:regimes}. With
$r_{lk}=\|\mathbf{u}_k-\mathbf{p}_l\|$ and $\theta_{lk}$ the angle
of \ac{UE} $k$ from $\hat{\mathbf{e}}_l$, the distance to the $n$-th
antenna and its Fresnel expansion are \cite{liu2023nftutorial}
\begin{equation}
\begin{aligned}
r_{lk,n}&=\sqrt{r_{lk}^2-2{b_n} d\,r_{lk}\cos\theta_{lk}
+{b_n}^2d^2}\\
&\approx r_{lk}
\underbrace{-\,{b_n} d\cos\theta_{lk}}_{\text{direction}}
+\underbrace{\frac{{b_n}^2d^2\sin^2\theta_{lk}}{2r_{lk}}}_{\text{curvature}}.
\end{aligned}
\label{eq:fresnel}
\end{equation}
At the array edge, $|{b_n}|d=D_{\mathrm{AP}}/2$, the curvature term
adds the phase
\begin{equation}
\underbrace{\frac{\pi D_{\mathrm{AP}}^2\sin^2\theta_{lk}}{4\lambda r_{lk}}}_{\text{largest curvature phase}}
\le\frac{\pi}{8},
\qquad r_{lk}\ge Z(D_{\mathrm{AP}}).
\label{eq:edge_phase}
\end{equation}
For a compact \ac{AP}, $Z(D_{\mathrm{AP}})=9.6$~m for $N=16$ at
$3.5$~GHz. We assume $r_{lk}\ge Z(D_{\mathrm{AP}})$, $\forall l,k$, so
every \ac{UE} is in the \ac{FF} of every \ac{AP}, with channel
\begin{equation}
\mathbf{h}_{lk}=\sqrt{\mathcal{G}_{lk}}\Big(
\underbrace{\sqrt{\tfrac{\kR}{\kR+1}}\,
e^{j\left(\mathrm{o}_l-\frac{2\pi}{\lambda}r_{lk}\right)}
\mathbf{a}(\theta_{lk})}_{\text{LoS: plane wave}}
+\underbrace{\sqrt{\tfrac{1}{\kR+1}}\,\mathbf{g}_{lk}}_{\text{NLoS}}
\Big),
\label{eq:channel_ap}
\end{equation}
where $\mathcal{G}_{lk}=\mathcal{G}_0(r_{lk}/d_0)^{-\alpha}$ is the large-scale
gain with reference gain $\mathcal{G}_0$ at distance $d_0$ and path-loss
exponent $\alpha$, $\kR$ is the Rician factor,
$\mathbf{g}_{lk}\sim\mathcal{CN}(\mathbf{0},\mathbf{I}_N)$,
$[\mathbf{a}(\theta)]_n=e^{j\pi{b_n}\cos\theta}$ is the steering
vector given by the direction term in \eqref{eq:fresnel}, and
$\mathrm{o}_l$ is the phase offset of \ac{AP} $l$. The steering vector
carries only the direction; the range enters only through
$\mathcal{G}_{lk}$ and $2\pi r_{lk}/\lambda$.
\subsubsection{A Cluster Sees a Curved Wavefront}
At the \ac{CPU}, the \ac{LoS} phase of \ac{AP} $l$ also contains the
unknown oscillator phase $\vartheta_k$ of the \ac{UE},
$\Phi_{lk}=\vartheta_k+\mathrm{o}_l-2\pi r_{lk}/\lambda$. A single \ac{AP}
cannot separate $r_{lk}$ from $\vartheta_k$, so its distance phase
reveals nothing about the range. A cluster can, because the phase
\emph{differences} between its \acp{AP} do not depend on $\vartheta_k$
\begin{equation}
\Phi_{lk}-\Phi_{l'k}=
\underbrace{\frac{2\pi}{\lambda}\big(r_{l'k}-r_{lk}\big)}_{\text{range difference}}
+\underbrace{\mathrm{o}_l-\mathrm{o}_{l'}}_{\text{sync residual}}.
\label{eq:phase_diff}
\end{equation}
They trace the spherical wavefront across the cluster
\cite{mylonopoulos2025los,mylonopoulos2025vela}. For a cluster
$\mathcal{C}$, let
$\mathbf{c}=\frac{1}{|\mathcal{C}|}\sum_{l\in\mathcal{C}}\mathbf{p}_l$
be its center, $r_k=\|\mathbf{u}_k-\mathbf{c}\|$ the distance of the
\ac{UE} from it, $\hat{\mathbf{v}}_k=(\mathbf{u}_k-\mathbf{c})/r_k$ the
corresponding unit direction, and
$\mathbf{P}_k^{\perp}=\mathbf{I}_2-\hat{\mathbf{v}}_k\hat{\mathbf{v}}_k^{T}$
the projection onto the direction perpendicular to
$\hat{\mathbf{v}}_k$. Expanding $r_{lk}$ around $\mathbf{c}$ as in
\eqref{eq:fresnel} yields
\begin{equation}
\begin{aligned}
r_{lk}&\approx r_k
\underbrace{-\,\hat{\mathbf{v}}_k^{T}(\mathbf{p}_l-\mathbf{c})}_{\text{direction}}
+\underbrace{\frac{\|\mathbf{P}_k^{\perp}(\mathbf{p}_l-\mathbf{c})\|^2}{2r_k}}_{\text{cumulative curvature}},\\
\psi_k(\mathcal{C})&=
\underbrace{\frac{\pi}{\lambda r_k}\max_{l\in\mathcal{C}}
\big\|\mathbf{P}_k^{\perp}(\mathbf{p}_l-\mathbf{c})\big\|^2}_{\text{largest curvature phase}}\le\frac{\pi D(\mathcal{C})^2}{\lambda r_k},
\end{aligned}
\label{eq:curvature}
\end{equation}
where $\psi_k(\mathcal{C})$ is the largest phase that the curvature term
adds across the cluster, and the bound uses
$\|\mathbf{P}_k^{\perp}(\mathbf{p}_l-\mathbf{c})\|\le
\|\mathbf{p}_l-\mathbf{c}\|\le D(\mathcal{C})$. The curvature thus
grows with the square of the aperture \eqref{eq:aperture}, most when
the cluster extends transversally to the \ac{UE}, and so does the
Rayleigh distance of the cluster,
\begin{equation}
\underbrace{Z\big(D(\mathcal{C})\big)}_{\text{cluster}}
=\Big(\frac{D(\mathcal{C})}{D_{\mathrm{AP}}}\Big)^2
\underbrace{Z(D_{\mathrm{AP}})}_{\text{single AP}}.
\label{eq:rayleigh_cluster}
\end{equation}
For $D(\mathcal{C})=60$~m, $Z(D(\mathcal{C}))\approx84$~km, so a
\ac{UE} at tens of meters has
$Z(D_{\mathrm{AP}})\le r_{lk}\ll Z(D(\mathcal{C}))$: it is in the
\ac{FF} of every \ac{AP} but deep in the \ac{NF} of the cluster, which
acts as a virtual \ac{XLMIMO} array. We call this regime the
\emph{cumulative} \ac{NF}; how much of its curvature becomes position
information depends on the spread of directions, which the Fisher
information, presented in Section~\ref{sec:problem}, quantifies.

The phase differences in \eqref{eq:phase_diff} carry range information
only if the oscillators of the \acp{AP} are aligned; otherwise, the
unknown offset $\mathrm{o}_l-\mathrm{o}_{l'}$ in \eqref{eq:phase_diff} masks
the range difference $\frac{2\pi}{\lambda}(r_{l'k}-r_{lk})$. Therefore assuming \acp{AP} are phase-synchronized, e.g., over
the air \cite{ganesan2024beamsync}, and calibrated for reciprocity, so
that only small residual offsets
$\mathrm{o}_l\sim\mathcal{N}(0,s_{\mathrm{sync}}^2)$ remain, independent
across \acp{AP} and of the \ac{UE}; $s_{\mathrm{sync}}$ measures the
synchronization quality. Since the \acp{AP} are tens of meters apart,
the distance phases wrap many times across the cluster, which
therefore behaves as a sparse array with spurious peaks; as in
\cite{fascista2024phasecoherent}, the per-\ac{AP} directions give a
coarse position that removes this ambiguity. Finally, the \ac{LoS}
phase in \eqref{eq:channel_ap} is a deterministic function of
$\mathbf{u}_k$ for sensing, but it is modeled as uniformly random for
communication, which does not track the position
\cite{ozdogan2019rician}.
\subsection{Signal Model}
\label{sec:signal}

The network operates in \ac{TDD} over coherence blocks of
$\mathrm{T}_c=\mathrm{T}_p+\mathrm{T}_d$ symbols: $\mathrm{T}_p$ uplink pilot symbols,
which both clusters receive, and $\mathrm{T}_d$ downlink data symbols,
which only the communication cluster sends. The fronthaul is
error-free but has limited capacity. In the uplink, each \ac{AP}
correlates its received signal with the orthogonal pilots and
forwards the $N$-dimensional observation $\mathbf{y}_{lk}$ in
\eqref{eq:pilot} for each associated \ac{UE} $k$ to the \ac{CPU}.
Each \ac{AP} supports at most $F_{\max}$ such per-\ac{UE}
observation vectors per coherence block, defining its uplink
forwarding slots. In the downlink, each \ac{AP} computes its
precoders locally, so the \ac{CPU} sends only the $\mathrm{T}_d$
data symbols of each served \ac{UE}, at most
$U_{\max}\mathrm{T}_d$ symbols per block by \eqref{eq:clusters}.

\subsubsection{Uplink Pilot Transmission}
\ac{UE} $k$ sends the pilot $\mathbf{q}_k\in\mathbb{C}^{\mathrm{T}_p}$ with
power $p_k\le P_{\mathrm{UE}}$, and \ac{AP} $l$ receives
\begin{equation}
\mathbf{Y}_l=\sum_{i\in\mathcal{K}}
\underbrace{\sqrt{p_i}\,e^{j\vartheta_i}\mathbf{h}_{li}\mathbf{q}_i^{T}}_{\text{pilot of UE }i}
+\mathbf{N}_l,
\qquad
\underbrace{\mathbf{q}_k^{H}\mathbf{q}_i=\mathrm{T}_p\mathbb{I}\{k{=}i\}}_{\text{orthogonal pilots}},
\label{eq:pilot_rx}
\end{equation}
where $\vartheta_i$ is the oscillator phase of \ac{UE} $i$, common to
all \acp{AP}, $\mathbf{N}_l$ has independent $\mathcal{CN}(0,s_{\mathrm{rx}}^2)$
entries, $\mathbb{I}\{k{=}i\}$ is the Kronecker delta, and hence
$\mathrm{T}_p\ge K$. Correlating with $\mathbf{q}_k$ removes the other
\acp{UE}:
\begin{equation}
\mathbf{y}_{lk}=\frac{1}{\sqrt{\mathrm{T}_p}}\mathbf{Y}_l\mathbf{q}_k^{*}
=\underbrace{\sqrt{\mathrm{T}_p p_k}\,e^{j\vartheta_k}}_{\text{pilot gain}}
\underbrace{\mathbf{h}_{lk}}_{\text{channel}}
+\underbrace{\mathbf{n}_{lk}}_{\text{noise}},
\label{eq:pilot}
\end{equation}
with $\mathbf{n}_{lk}\sim\mathcal{CN}(\mathbf{0},s_{\mathrm{rx}}^2\mathbf{I}_N)$.
The \acp{AP} in $\mathcal{C}_k^{\mathrm{C}}$ use \eqref{eq:pilot} to
estimate $\mathbf{h}_{lk}$ for data, and the \ac{CPU} stacks it over
$\mathcal{C}_k^{\mathrm{L}}$ to locate the \ac{UE}. Inserting
\eqref{eq:channel_ap} gives
\begin{equation}
\begin{aligned}
\mathbf{y}_k^{\mathrm{L}}&=
\underbrace{\mathcal{V}_k\,e^{j\vartheta_k}}_{\text{unknown gain}}
\boldsymbol{\mu}_k(\mathbf{u}_k)
+\underbrace{\tilde{\mathbf{n}}_k}_{\text{NLoS + noise}},\\
\boldsymbol{\mu}_k(\mathbf{u}_k)&=
\underbrace{\Big[\sqrt{\mathcal{G}_{lk}}\,
e^{j\left(\mathrm{o}_l-\frac{2\pi}{\lambda}r_{lk}\right)}
\mathbf{a}^{T}(\theta_{lk})\Big]^{T}_{l\in\mathcal{C}_k^{\mathrm{L}}}}_{\text{position signature}},
\end{aligned}
\label{eq:loc_obs}
\end{equation}
where $\mathcal{V}_k^2=\mathrm{T}_pp_k\kR/(\kR+1)$ and
$\tilde{\mathbf{n}}_k\sim\mathcal{CN}(\mathbf{0},\mathbf{Q}_k)$
with
\begin{equation}
\mathbf{Q}_k=\mathrm{blkdiag}\big\{s_{\mathrm{obs},lk}^2\mathbf{I}_N\big\}_{l\in\mathcal{C}_k^{\mathrm{L}}},
\quad
\underbrace{s_{\mathrm{obs},lk}^2=\frac{\mathrm{T}_pp_k\mathcal{G}_{lk}}{\kR+1}+s_{\mathrm{rx}}^2}_{\text{NLoS + noise power}}.
\label{eq:cov_loc}
\end{equation}
The unknowns are $\mathbf{u}_k$, $\vartheta_k$, and $\{\mathrm{o}_l\}$.
For $s_{\mathrm{sync}}\to\infty$, each block of \eqref{eq:loc_obs} has its
own unknown phase, the differences \eqref{eq:phase_diff} are lost, and
only the per-\ac{AP} directions and gains remain. This case defines the
non-coherent benchmark of Section~\ref{sec:sim}.

\subsubsection{Downlink Data Transmission}
\ac{AP} $l$ sends
\begin{equation}
\mathbf{x}_l=\sum_{k\in\mathcal{D}_l}\sqrt{\mathcal{Q}_{lk}}\,\mathbf{w}_{lk}s_k,
\qquad
\underbrace{\textstyle\sum_{k\in\mathcal{D}_l}\mathcal{Q}_{lk}\le P_{\max}}_{\text{AP power}},
\label{eq:dl_tx}
\end{equation}
where $s_k$ is the unit-power symbol of \ac{UE} $k$, $\mathcal{Q}_{lk}$ its
power, and $\mathbf{w}_{lk}\in\mathbb{C}^{N}$ the precoder with
$\mathbb{E}\{\|\mathbf{w}_{lk}\|^2\}=1$; as the precoders are built
from estimates of $e^{j\vartheta_k}\mathbf{h}_{lk}$, $\vartheta_k$
rotates all \acp{AP} equally. \ac{UE} $k$ receives
\begin{equation}
y_k=\underbrace{\zeta_{kk}s_k}_{\text{desired}}
+\underbrace{\textstyle\sum_{i\neq k}\zeta_{ki}s_i}
_{\text{interference}}
+\underbrace{n_k}_{\text{noise}},
\label{eq:dl_rx}
\end{equation}
where $\zeta_{ki}=\sum_{l\in\mathcal{C}_i^{\mathrm{C}}}\!\!\sqrt{\mathcal{Q}_{li}}\,
\mathbf{h}_{lk}^{H}\mathbf{w}_{li}$ is the effective gain from the cluster of \ac{UE}
$i$ to \ac{UE} $k$ and $n_k\sim\mathcal{CN}(0,s_{\mathrm{rx}}^2)$. Since the
\ac{UE} does not know $\zeta_{kk}$, the use-and-then-forget bound
\cite{demir2021cellfree} gives the achievable \ac{SE}
\begin{subequations}\label{eq:se}
\begin{equation}
\mathrm{SE}_k=\underbrace{\frac{\mathrm{T}_d}{\mathrm{T}_c}}_{\text{pilot overhead}}
\log_2\left(1+\mathrm{SINR}_k\right),
\label{eq:se_rate}
\end{equation}
where $\mathrm{SINR}_k$ is the effective \ac{SINR},
\begin{equation}
\mathrm{SINR}_k=\frac{\overbrace{|\mathbb{E}\{\zeta_{kk}\}|^2}^{\text{desired signal}}}
{\underbrace{\textstyle\sum_{i\in\mathcal{K}}\mathbb{E}\{|\zeta_{ki}|^2\}
-|\mathbb{E}\{\zeta_{kk}\}|^2}_{\text{interference + gain uncertainty}}+s_{\mathrm{rx}}^2}.
\label{eq:sinr_def}
\end{equation}
\end{subequations}
One pilot \eqref{eq:pilot} thus feeds both services: the \ac{SE}\eqref{eq:se}
of a few strong plane-wave links and the position signature
\eqref{eq:loc_obs} of the whole cluster.

\section{Problem Formulation}
\label{sec:problem}

This section derives closed-form expressions for the communication
\ac{SINR} in Section~\ref{sec:prob_se} and for the position error bound
in Section~\ref{sec:prob_peb}, which quantify how fast the data of a
\ac{UE} can flow and how accurately it can be sensed, respectively. It
then states the joint problem in Section~\ref{sec:prob_opt}.

\subsection{Spectral Efficiency of the Communication Cluster}
\label{sec:prob_se}

Each \ac{AP} of the communication cluster estimates its channel from
\eqref{eq:pilot} and beams the data back along this estimate. With the
random \ac{LoS} phase of the communication model, $\mathbf{h}_{lk}$ has
zero mean and covariance
\begin{equation}
\mathbf{R}_{lk}=\mathbb{E}\{\mathbf{h}_{lk}\mathbf{h}_{lk}^{H}\}
=\frac{\mathcal{G}_{lk}}{\kR+1}\Big(
\underbrace{\kR\,\mathbf{a}(\theta_{lk})\mathbf{a}^{H}(\theta_{lk})}_{\text{LoS}}
+\underbrace{\mathbf{I}_N}_{\text{NLoS}}\Big).
\label{eq:cov}
\end{equation}
We use the element-wise minimum mean-square error (EW-MMSE)
estimator, which neglects the spatial correlation and needs only
$\mathcal{G}_{lk}$ \cite{demir2021cellfree}, and maximum-ratio precoding,
which needs no exchange of channel information between \acp{AP}
\begin{equation}
\begin{aligned}
\hat{\mathbf{h}}_{lk}&=\underbrace{\frac{\sqrt{\mathrm{T}_pp_k}\,\mathcal{G}_{lk}}{\mathrm{T}_pp_k\mathcal{G}_{lk}+s_{\mathrm{rx}}^2}}_{c_{lk}}\mathbf{y}_{lk},
\qquad
\mathbf{w}_{lk}=\frac{\hat{\mathbf{h}}_{lk}}{\sqrt{N\Gamma_{lk}}},\\
\Gamma_{lk}&=\underbrace{\frac{\mathrm{T}_pp_k\mathcal{G}_{lk}^2}{\mathrm{T}_pp_k\mathcal{G}_{lk}+s_{\mathrm{rx}}^2}}_{\text{estimate power per antenna}}.
\end{aligned}
\label{eq:estimate}
\end{equation}
The pilot powers are fixed to $p_k=P_{\mathrm{UE}}$, and the common
phase $e^{j\vartheta_k}$ in \eqref{eq:pilot} does not affect any
magnitude below. The expectations in \eqref{eq:se} reduce to three
moments of a single link, with $\xi_{lk}$ and $\mathcal{X}_{lk,i}$ given in
Lemma~\ref{lem:se},
\begin{equation}
\begin{aligned}
\mathbb{E}\{\mathbf{h}_{lk}^{H}\mathbf{w}_{lk}\}&=\sqrt{N\Gamma_{lk}},
&&\text{(coherent gain)}\\
\mathrm{Var}\{\mathbf{h}_{lk}^{H}\mathbf{w}_{lk}\}&=\mathcal{G}_{lk}\xi_{lk},
&&\text{(gain uncertainty)}\\
\mathbb{E}\{|\mathbf{h}_{lk}^{H}\mathbf{w}_{li}|^2\}&=\mathcal{G}_{lk}\mathcal{X}_{lk,i},\ i\neq k,
&&\text{(leakage)}
\end{aligned}
\label{eq:moments}
\end{equation}
which follow from \eqref{eq:cov} and \eqref{eq:estimate} through
$\mathbb{E}\{\mathbf{h}_{lk}^{H}\hat{\mathbf{h}}_{lk}\}=c_{lk}\sqrt{\mathrm{T}_pp_k}\,\mathrm{tr}(\mathbf{R}_{lk})=N\Gamma_{lk}$
and the two second-order statistics
\begin{equation}
\begin{aligned}
\mathrm{Var}\{\|\mathbf{h}_{lk}\|^2\}&=\frac{N\mathcal{G}_{lk}^2(1+2\kR)}{(\kR+1)^2},\\
\mathrm{tr}(\mathbf{R}_{lk}\mathbf{R}_{li})&=
\frac{N\mathcal{G}_{lk}\mathcal{G}_{li}}{(\kR+1)^2}
\big(\kR^2N\underbrace{T_{lk,i}}_{\text{angular overlap}}+2\kR+1\big),
\end{aligned}
\label{eq:second_order}
\end{equation}
where
$T_{lk,i}=|\mathbf{a}^{H}(\theta_{lk})\mathbf{a}(\theta_{li})|^2/N^2\in[0,1]$
measures how similarly \ac{AP} $l$ sees \acp{UE} $k$ and $i$. Since the
channels of different \acp{AP} are independent, the per-link moments
add up over the cluster, which yields the following result.

\begin{lemma}\label{lem:se}
With orthogonal pilots, maximum-ratio precoding, and the channel model
\eqref{eq:channel_ap}, the effective \ac{SINR} \eqref{eq:se} of
\ac{UE} $k$ is
\begin{equation}
\mathrm{SINR}_k=\frac{\overbrace{N\Big(\textstyle\sum_{l\in\mathcal{C}_k^{\mathrm{C}}}
\sqrt{\mathcal{Q}_{lk}\Gamma_{lk}}\Big)^2}^{\text{coherent array and cluster gain}}}
{\underbrace{\textstyle\sum_{i\neq k}\sum_{l\in\mathcal{C}_i^{\mathrm{C}}}
\mathcal{Q}_{li}\mathcal{G}_{lk}\mathcal{X}_{lk,i}}_{\text{inter-user interference}}
+\underbrace{\textstyle\sum_{l\in\mathcal{C}_k^{\mathrm{C}}}
\mathcal{Q}_{lk}\mathcal{G}_{lk}\xi_{lk}}_{\text{channel uncertainty}}
+s_{\mathrm{rx}}^2},
\label{eq:sinr_cf}
\end{equation}
where
\begin{equation*}
\begin{aligned}
\xi_{lk}&=\frac{\mathrm{T}_pp_k\mathcal{G}_{lk}(1+2\kR)/(\kR+1)^2+s_{\mathrm{rx}}^2}
{\mathrm{T}_pp_k\mathcal{G}_{lk}+s_{\mathrm{rx}}^2}\le1,\\
\mathcal{X}_{lk,i}&=\frac{\mathrm{T}_pp_i\mathcal{G}_{li}(\kR^2NT_{lk,i}+2\kR+1)/(\kR+1)^2
+s_{\mathrm{rx}}^2}{\mathrm{T}_pp_i\mathcal{G}_{li}+s_{\mathrm{rx}}^2}.
\end{aligned}
\end{equation*}
\end{lemma}

\begin{proof}
%\textit{Proof:} 
By \eqref{eq:moments} and the independence across
\acp{AP}, $\mathbb{E}\{\zeta_{kk}\}=\sum_{l}\sqrt{\mathcal{Q}_{lk}N\Gamma_{lk}}$ and
\begin{equation}
\mathbb{E}\{|\zeta_{ki}|^2\}=
\begin{cases}
|\mathbb{E}\{\zeta_{kk}\}|^2+\sum_{l}\mathcal{Q}_{lk}\mathcal{G}_{lk}\xi_{lk}, & i=k,\\
\sum_{l}\mathcal{Q}_{li}\mathcal{G}_{lk}\mathcal{X}_{lk,i}, & i\neq k,
\end{cases}
\label{eq:zeta_moments}
\end{equation}
with the sums over $\mathcal{C}_i^{\mathrm{C}}$; inserting these into
\eqref{eq:sinr_def} gives \eqref{eq:sinr_cf}.
\end{proof}
By Lemma~\ref{lem:se}, an \ac{AP} adds the amplitude
$\sqrt{\mathcal{Q}_{lk}\Gamma_{lk}}$, which scales with $\mathcal{G}_{lk}$, so a
distant \ac{AP} contributes less while consuming power and fronthaul
resources, and through $T_{lk,i}$ a strong \ac{LoS} link also
interferes with \acp{UE} in similar directions: both favor a compact
communication cluster.

\subsection{Sensing Accuracy of the Sensing Cluster}
\label{sec:prob_peb}

The accuracy of any unbiased estimate is limited by the Fisher
information that \eqref{eq:loc_obs} carries about $\mathbf{u}_k$,
whose inverse is the \ac{CRB} \cite{li2024nfispac}. The observation is
Gaussian with mean
$\mathbf{m}_k=\mathcal{V}_ke^{j\vartheta_k}\boldsymbol{\mu}_k(\mathbf{u}_k)$ and
covariance $\mathbf{Q}_k$, both depending on
$\boldsymbol{\eta}_k=[\mathbf{u}_k^{T},\vartheta_k,\{\mathrm{o}_l\}]^{T}$.
We use the per-\ac{UE} hybrid \ac{CRB}, which uses only the pilot of
\ac{UE} $k$ and treats $\{\mathrm{o}_l\}$ as random with the prior of
Section~\ref{sec:channel}; joint processing of all pilots could also
learn the shared offsets and only lower it, so it is conservative.
The Fisher matrix
$\mathbf{F}_k\in\mathbb{R}^{(3+|\mathcal{C}_k^{\mathrm{L}}|)\times(3+|\mathcal{C}_k^{\mathrm{L}}|)}$,
ordered as $\boldsymbol{\eta}_k$, follows from the Slepian--Bangs
formula:
\begin{equation}
[\mathbf{F}_k]_{ij}=
\underbrace{2\,\mathrm{Re}\Big\{\frac{\partial\mathbf{m}_k^{H}}{\partial\eta_i}
\mathbf{Q}_k^{-1}\frac{\partial\mathbf{m}_k}{\partial\eta_j}\Big\}}_{\text{mean}}
+\underbrace{\mathrm{tr}\Big(\mathbf{Q}_k^{-1}\frac{\partial\mathbf{Q}_k}{\partial\eta_i}
\mathbf{Q}_k^{-1}\frac{\partial\mathbf{Q}_k}{\partial\eta_j}\Big)}_{\text{covariance}}.
\label{eq:slepian}
\end{equation}
The position acts on block $l$ of $\mathbf{m}_k$ through the range,
the angle, and the gain, whose gradients are
\begin{equation}
\nabla_{\mathbf{u}}r_{lk}=\hat{\mathbf{v}}_{lk},
\quad
\nabla_{\mathbf{u}}\theta_{lk}=\frac{\hat{\mathbf{v}}_{lk}^{\perp}}{r_{lk}},
\quad
\nabla_{\mathbf{u}}\sqrt{\mathcal{G}_{lk}}=-\frac{\alpha\sqrt{\mathcal{G}_{lk}}}{2r_{lk}}\hat{\mathbf{v}}_{lk},
\label{eq:gradients}
\end{equation}
where $\hat{\mathbf{v}}_{lk}=(\mathbf{u}_k-\mathbf{p}_l)/r_{lk}$ is the
direction from \ac{AP} $l$ to \ac{UE} $k$ and
$\hat{\mathbf{v}}_{lk}^{\perp}$ is the orthogonal unit vector oriented
toward increasing $\theta_{lk}$. With
$\dot{\mathbf{a}}=\partial\mathbf{a}/\partial\theta$, the chain rule gives
\begin{equation}
\frac{\partial\mathbf{m}_{lk}}{\partial\mathbf{u}_k^{T}}=
\mathcal{V}_ke^{j\Phi_{lk}}\sqrt{\mathcal{G}_{lk}}\Big[
\underbrace{-j\tfrac{2\pi}{\lambda}\mathbf{a}\hat{\mathbf{v}}_{lk}^{T}}_{\text{distance phase}}
+\underbrace{\tfrac{1}{r_{lk}}\dot{\mathbf{a}}\hat{\mathbf{v}}_{lk}^{\perp T}}_{\text{steering}}
-\underbrace{\tfrac{\alpha}{2r_{lk}}\mathbf{a}\hat{\mathbf{v}}_{lk}^{T}}_{\text{amplitude}}\Big],
\label{eq:dmu}
\end{equation}
with $\Phi_{lk}$ from Section~\ref{sec:channel}, while
$\partial\mathbf{m}_{lk}/\partial\vartheta_k=\partial\mathbf{m}_{lk}/\partial\mathrm{o}_l=j\mathbf{m}_{lk}$.
The three parts of \eqref{eq:dmu} are mutually orthogonal in
\eqref{eq:slepian}, because $\mathbf{a}^{H}\dot{\mathbf{a}}=0$ for the
centered \ac{ULA} and the distance-phase part is in quadrature with the
amplitude part. Using $\|\mathbf{a}\|^2=N$ and
$\|\dot{\mathbf{a}}\|^2=\pi^2N(N^2-1)\sin^2\theta_{lk}/12$, \ac{AP} $l$
contributes to the Fisher information on $(\mathbf{u}_k,\vartheta_k,\mathrm{o}_l)$
\begin{equation}
\underbrace{\mathcal{B}_{lk}
\begin{bmatrix}\mathbf{g}_{lk}\mathbf{g}_{lk}^{T}&\mathbf{g}_{lk}\\
\mathbf{g}_{lk}^{T}&1\end{bmatrix}}_{\text{phase}}
+\underbrace{\mathcal{B}_{lk}\big(f_{lk}\hat{\mathbf{v}}_{lk}^{\perp}\hat{\mathbf{v}}_{lk}^{\perp T}
+e_{lk}\hat{\mathbf{v}}_{lk}\hat{\mathbf{v}}_{lk}^{T}\big)}_{\text{direction and path loss, on }\mathbf{u}_k\text{ only}},
\label{eq:fim_ap}
\end{equation}
where $\mathbf{g}_{lk}=[-\frac{2\pi}{\lambda}\hat{\mathbf{v}}_{lk}^{T},1]^{T}$
stacks the phase sensitivities to $\mathbf{u}_k$ and $\vartheta_k$, and
\begin{equation}
\begin{aligned}
&\underbrace{\mathcal{B}_{lk}=\frac{2\mathcal{V}_k^2N\mathcal{G}_{lk}}{s_{\mathrm{obs},lk}^2}}_{\text{effective SNR}},
\qquad
f_{lk}=\frac{\pi^2(N^2-1)\sin^2\theta_{lk}}{12r_{lk}^2},\\
&e_{lk}=\frac{\alpha^2}{4r_{lk}^2}\Big(1+\underbrace{\frac{2\mathrm{T}_pp_k\mathcal{G}_{lk}}
{\kR(\kR+1)s_{\mathrm{obs},lk}^2}}_{\text{from covariance}}\Big),
\end{aligned}
\label{eq:weights}
\end{equation}
The phases are eliminated in two steps. As the offsets are independent
with prior information $1/s_{\mathrm{sync}}^2$, the hybrid Fisher
information \cite{vantrees2007bayesian} adds $1/s_{\mathrm{sync}}^2$ to the
$\mathrm{o}_l$ entry of \eqref{eq:fim_ap}, and its Schur complement leaves
\begin{equation}
\mathcal{B}_{lk}\mathbf{g}_{lk}\mathbf{g}_{lk}^{T}
-\frac{\mathcal{B}_{lk}^2\,\mathbf{g}_{lk}\mathbf{g}_{lk}^{T}}{\mathcal{B}_{lk}+s_{\mathrm{sync}}^{-2}}
=\underbrace{\frac{\mathcal{B}_{lk}}{1+\mathcal{B}_{lk}s_{\mathrm{sync}}^2}}_{\tilde{\mathcal{B}}_{lk}\text{: sync-limited weight}}
\mathbf{g}_{lk}\mathbf{g}_{lk}^{T}.
\label{eq:sync_schur}
\end{equation}
Summing \eqref{eq:sync_schur} over the cluster and eliminating the
common phase $\vartheta_k$ by a second Schur complement
\cite{shen2010fundamental} removes the mean direction:
\begin{equation}
\Big(\frac{2\pi}{\lambda}\Big)^2\bigg[
\sum_{l}\tilde{\mathcal{B}}_{lk}\hat{\mathbf{v}}_{lk}\hat{\mathbf{v}}_{lk}^{T}
-\underbrace{\frac{\big(\sum_{l}\tilde{\mathcal{B}}_{lk}\hat{\mathbf{v}}_{lk}\big)
\big(\sum_{l}\tilde{\mathcal{B}}_{lk}\hat{\mathbf{v}}_{lk}\big)^{T}}{\sum_{l}\tilde{\mathcal{B}}_{lk}}}_{\text{lost to the unknown }\vartheta_k}\bigg].
\label{eq:theta_schur}
\end{equation}
Combining \eqref{eq:fim_ap}--\eqref{eq:theta_schur} proves the
following lemma.

\begin{lemma}\label{lem:fim}
After eliminating $\vartheta_k$ and $\{\mathrm{o}_l\}$, the Fisher
information about the position of \ac{UE} $k$ provided by the cluster
$\mathcal{C}_k^{\mathrm{L}}$ is
\begin{equation}
\begin{aligned}
\mathbf{J}_k={}&\underbrace{\Big(\frac{2\pi}{\lambda}\Big)^2
\textstyle\sum_{l\in\mathcal{C}_k^{\mathrm{L}}}\tilde{\mathcal{B}}_{lk}
(\hat{\mathbf{v}}_{lk}-\bar{\mathbf{v}}_k)
(\hat{\mathbf{v}}_{lk}-\bar{\mathbf{v}}_k)^{T}}_{\text{cumulative curvature (inter-AP phases)}}\\
&+\underbrace{\textstyle\sum_{l\in\mathcal{C}_k^{\mathrm{L}}}\mathcal{B}_{lk}f_{lk}
\hat{\mathbf{v}}_{lk}^{\perp}\hat{\mathbf{v}}_{lk}^{\perp T}}_{\text{per-AP direction}}
+\underbrace{\textstyle\sum_{l\in\mathcal{C}_k^{\mathrm{L}}}\mathcal{B}_{lk}e_{lk}
\hat{\mathbf{v}}_{lk}\hat{\mathbf{v}}_{lk}^{T}}_{\text{path loss}},
\end{aligned}
\label{eq:fim}
\end{equation}
where
$\bar{\mathbf{v}}_k=\sum_l\tilde{\mathcal{B}}_{lk}\hat{\mathbf{v}}_{lk}/\sum_l\tilde{\mathcal{B}}_{lk}$
is weighted mean direction.
\end{lemma}

Lemma~\ref{lem:fim} assumes the known path-loss model; with unknown
amplitudes, e.g., due to shadowing, only the small path-loss term
vanishes. It also relies on the per-\ac{AP} \ac{FF} model in
\eqref{eq:channel_ap} rather than the exact spherical-wave model in
\eqref{eq:fresnel}; Section~\ref{sec:sim} confirms numerically that
both give practically the same Fisher information.

Each \ac{AP} contributes direction information through its own array
and weak range information through its path loss. The first term of
\eqref{eq:fim} is new: carried by the phase differences in
\eqref{eq:phase_diff}, it grows with the spread of the directions
around their mean, as the curvature \eqref{eq:curvature} grows with
the aperture, and its prefactor $(2\pi/\lambda)^2\approx5\times10^{3}$
at $3.5$~GHz makes the cumulative \ac{NF} valuable. Synchronization
enters only through $\tilde{\mathcal{B}}_{lk}\le1/s_{\mathrm{sync}}^2$, which
equals $\mathcal{B}_{lk}$ for $s_{\mathrm{sync}}=0$ and removes the first term
for $s_{\mathrm{sync}}\to\infty$: no \ac{AP} can contribute more
curvature information than the synchronization allows, so accuracy
improves only by adding \acp{AP} that widen the spread. The accuracy
is summarized by the \ac{PEB}, given by 
\begin{equation}
\mathrm{PEB}_k=\underbrace{\sqrt{\mathrm{tr}\big(\mathbf{J}_k^{-1}\big)}}_{\text{bound on RMS position error [m]}}
=\sqrt{\frac{\mathrm{tr}(\mathbf{J}_k)}{\det(\mathbf{J}_k)}},
\label{eq:peb}
\end{equation}
where the second form holds for $2\times2$ matrices.
$\mathrm{PEB}_k=\infty$ if $\mathbf{J}_k$ is singular, i.e., for an
empty cluster; for a single \ac{AP} or collinear \acp{AP}, the first
term of \eqref{eq:fim} is rank-deficient, but the per-\ac{AP} terms
keep $\mathbf{J}_k$ invertible. Numerically, $\mathbf{J}_k$ is
singular if $\det(\mathbf{J}_k)\le\mathrm{tol}\,\mathrm{tr}(\mathbf{J}_k)^2$,
$\mathrm{tol}=10^{-12}$. Since \eqref{eq:fim} depends on the unknown
position, it is evaluated at a coarse estimate $\hat{\mathbf{u}}_k$
from the per-\ac{AP} directions, giving
$\mathrm{PEB}_k(\hat{\mathbf{u}}_k)$.

\subsection{Joint Cluster Selection Problem}
\label{sec:prob_opt}

The network jointly optimizes the two clusters for every \ac{UE} and the
downlink power coefficients to maximize the total \ac{SE}, while
guaranteeing the required \ac{SE} and sensing accuracy for all
\acp{UE}. The optimization problem is formulated as
\begin{equation}
\begin{aligned}
\max_{\{a_{lk}^{\mathrm{C}},a_{lk}^{\mathrm{L}},\mathcal{Q}_{lk}\}}\quad
&\textstyle\sum_{k\in\mathcal{K}}\mathrm{SE}_k\\
\text{s.t.}\quad
&\mathrm{SE}_k\ge R_k,\ \forall k, &&\text{(rate QoS)}\\
&\mathrm{PEB}_k(\hat{\mathbf{u}}_k)\le{E}_k,\ \forall k, &&\text{(accuracy QoS)}\\
&a_{lk}^{\mathrm{C}}\le a_{lk}^{\mathrm{L}},\ \forall l,k, &&\text{(nesting)}\\
&\textstyle\sum_{k}a_{lk}^{\mathrm{C}}\le U_{\max},\ \forall l, &&\text{(AP load)}\\
&\textstyle\sum_{k}a_{lk}^{\mathrm{L}}\le F_{\max},\ \forall l, &&\text{(fronthaul)}\\
&\textstyle\sum_{k}\mathcal{Q}_{lk}\le P_{\max},\ \forall l, &&\text{(power)}\\
&0\le\mathcal{Q}_{lk}\le a_{lk}^{\mathrm{C}}P_{\max},\ \forall l,k,\\
&a_{lk}^{\mathrm{C}},a_{lk}^{\mathrm{L}}\in\{0,1\},\ \forall l,k.
\end{aligned}
\label{eq:problem}
\end{equation}
The fronthaul constraint caps each \ac{AP} at the $F_{\max}$ forwarding
slots of Section~\ref{sec:signal}; without it, every sensing cluster
would include every \ac{AP}, since by Proposition~\ref{prop:monotone}
an added \ac{AP} never degrades the accuracy. The downlink fronthaul needs
no separate constraint, because the load constraint already bounds it.

Problem \eqref{eq:problem} is a mixed-integer program, because it
optimizes the binary association variables
$a_{lk}^{\mathrm{C}},a_{lk}^{\mathrm{L}}$ jointly with the continuous
powers $\mathcal{Q}_{lk}$. It is also non-convex: the \ac{SE} is non-convex
in the powers, and the \ac{PEB} depends on the clusters through the
matrix inverse in \eqref{eq:peb}. With the nesting, each
\ac{AP}--\ac{UE} pair has three states (unused, sensing only, or both),
so exhaustive search visits $3^{LK}$ patterns, which is intractable for
practical $L$ and $K$.

The two lemmas make a low-complexity solution possible.
Lemma~\ref{lem:se} gives every \ac{SE} in closed form from large-scale
statistics, so the rate constraints can be checked after every change
of a cluster without Monte Carlo simulation. Since each \ac{AP} adds
the amplitude $\sqrt{\mathcal{Q}_{lk}\Gamma_{lk}}$, the lemma also ranks the
\acp{AP} for communication by link strength $\mathcal{G}_{lk}$, which
Stages~1 and 3 of Section~\ref{sec:proposed} use. Lemma~\ref{lem:fim}
gives the Fisher information as a sum of per-\ac{AP} terms, so adding
one \ac{AP} changes the \ac{PEB} by a closed-form update. Its first
term rewards \acp{AP} that widen the spread of directions, which
defines the ranking of Stage~2 and lets each candidate be evaluated
with a few scalar operations.

\section{Proposed QoS-Aware Dual-Cluster Association}
\label{sec:proposed}

The proposed algorithm follows the two rankings of
Section~\ref{sec:problem} in three stages: it forms the smallest
communication clusters that meet the rates, grows each localization
cluster around its communication cluster until the accuracy is met,
and adds data links, preferably from the localization clusters, to
raise the total \ac{SE}. It needs only $\mathcal{G}_{lk}$, the \ac{AP}
positions, $s_{\mathrm{sync}}$, and coarse positions $\hat{\mathbf{u}}_k$,
e.g., from the previous localization round or the per-\ac{AP}
directions, all of which change slowly, so it runs at the \ac{CPU} on
a large-scale time scale; the sensitivity to $\hat{\mathbf{u}}_k$ is
evaluated in Section~\ref{sec:sim}.

\subsection{QoS Profiles}
\label{sec:qos}

The requirements $(R_k,{E}_k)$ set the size of the two clusters;
Table~\ref{tab:qos} gives three representative profiles, motivated by
the use cases envisioned for 6G \cite{tataria2021what6g,liu2022isac},
with illustrative values. A rate-critical \ac{UE}, e.g., an
extended-reality headset, needs a strong communication cluster but
coarse positioning, so its two clusters may coincide; a
sensing-critical \ac{UE}, e.g., an industrial robot, needs little data
but millimeter accuracy, so its sensing cluster is wide and its
communication cluster minimal; a balanced \ac{UE}, e.g., a connected
vehicle, lies in between.

\begin{table}[t]
\centering
\caption{Representative QoS Profiles}
\label{tab:qos}
\footnotesize
\begin{tabular}{lccc}
\hline
Profile & $R_k$ [bit/s/Hz] & ${E}_k$ & Typical clusters\\
\hline
Rate-critical        & $3.0$ & $5$~cm  & $\mathcal{C}_k^{\mathrm{L}}\approx\mathcal{C}_k^{\mathrm{C}}$\\
Balanced             & $1.5$ & $2$~mm  & moderate both\\
Positioning-critical & $0.5$ & $1$~mm  & small $\mathcal{C}_k^{\mathrm{C}}$, large $\mathcal{C}_k^{\mathrm{L}}$\\
\hline
\end{tabular}
\end{table}
\subsection{Stage 1: Communication-Cluster Formation}
\label{sec:stage1}

Stage~1 starts from empty clusters,
$\mathcal{C}_k^{\mathrm{C}}=\mathcal{C}_k^{\mathrm{L}}=\emptyset$ for
all $k$, so that no \ac{AP} serves any \ac{UE} yet, i.e.,
$\mathcal{D}_l=\mathcal{F}_l=\emptyset$ for all $l$. It then adds one
\ac{AP}--\ac{UE} link at a time. After every addition, the sets
$\mathcal{D}_l$ and $\mathcal{F}_l$ of \eqref{eq:clusters} are updated,
and each \ac{AP} re-shares its power among the \acp{UE} it currently
serves by the fractional rule \cite{demir2021cellfree}
\begin{equation}
\mathcal{Q}_{lk}=\underbrace{P_{\max}}_{\text{AP budget}}\,
\underbrace{\frac{\mathcal{G}_{lk}^{\upsilon}}{\sum_{i\in\mathcal{D}_l}\mathcal{G}_{li}^{\upsilon}}}_{\text{share of UE }k},
\qquad k\in\mathcal{D}_l\neq\emptyset,
\label{eq:power}
\end{equation}
and $\mathcal{Q}_{lk}=0$ otherwise, where $\upsilon\in[0,1]$ sets how strongly
the power favors strong links. Rule \eqref{eq:power} meets the power
constraint of \eqref{eq:problem} with equality, so the powers follow
from the clusters, the association is the only decision, and
optimizing $\{\mathcal{Q}_{lk}\}$ afterwards could only increase the total
\ac{SE}. With the powers updated, all \acp{SE} are evaluated by
Lemma~\ref{lem:se}, and the \acp{UE} below their rate form the set
$\mathcal{K}^{\mathrm{def}}=\{k:\mathrm{SE}_k<R_k,\
\mathcal{A}_k^{\mathrm{C}}\neq\emptyset\}$. The next link goes to the
\ac{UE} with the largest rate deficit, which receives its strongest
admissible \ac{AP},
\begin{equation}
k^{\star}=\arg\max_{k\in\mathcal{K}^{\mathrm{def}}}\underbrace{\big(R_k-\mathrm{SE}_k\big)}_{\text{rate deficit}},
\qquad
l^{\star}=\arg\max_{l\in\mathcal{A}_{k^{\star}}^{\mathrm{C}}}\mathcal{G}_{lk^{\star}},
\label{eq:stage1}
\end{equation}
where an \ac{AP} is admissible only if it can still serve one more
\ac{UE} and, if it does not yet forward the pilot of this \ac{UE}, has
a free fronthaul slot:
\begin{equation}
\mathcal{A}_k^{\mathrm{C}}=\big\{l\notin\mathcal{C}_k^{\mathrm{C}}:
\underbrace{|\mathcal{D}_l|<U_{\max}}_{\text{load}},\
\underbrace{l\in\mathcal{C}_k^{\mathrm{L}}\ \text{or}\ |\mathcal{F}_l|<F_{\max}}_{\text{fronthaul}}\big\}.
\label{eq:admissible_c}
\end{equation}
\ac{AP} $l^{\star}$ joins both $\mathcal{C}_{k^{\star}}^{\mathrm{C}}$
and $\mathcal{C}_{k^{\star}}^{\mathrm{L}}$, and the powers and
\acp{SE} are updated again. Since a new link also interferes with
other \acp{UE}, a \ac{UE} that falls below its rate re-enters
$\mathcal{K}^{\mathrm{def}}$, and a \ac{UE} in deficit with
$\mathcal{A}_k^{\mathrm{C}}=\emptyset$ is declared in rate outage.
Stage~1 stops when $\mathcal{K}^{\mathrm{def}}=\emptyset$, i.e., when
every \ac{UE} meets its rate or is in outage. Since each \ac{UE}
receives its strongest \acp{AP} first and stops as soon as its rate
is met, its communication cluster contains only the \acp{AP} that the
rate requires.

\subsection{Stage 2: Localization-Cluster Formation}
\label{sec:stage2}

Each sensing cluster starts from the communication cluster of its
\ac{UE}, which enforces the nesting. Since each \ac{AP} can forward the
pilots of at most $F_{\max}$ \acp{UE}, the \acp{UE} compete for the
same \acp{AP}; Stage~2 therefore serves them in increasing order of
${E}_k$, so that the \acp{UE} with the strictest accuracy targets,
which need the most well-spread \acp{AP}, choose first. Stage~2 adds
one \ac{AP} at a time, the one that reduces the \ac{PEB} most among
$\mathcal{A}_k=\{l\notin\mathcal{C}_k^{\mathrm{L}}:|\mathcal{F}_l|<F_{\max}\}$,
\begin{equation}
l^{\star}=\arg\min_{\underbrace{l\in\mathcal{A}_k}_{\text{admissible}}}
\underbrace{\mathrm{PEB}_k\big(\mathcal{C}_k^{\mathrm{L}}\cup\{l\}\big)}_{\text{accuracy after adding }l},
\label{eq:greedy_loc}
\end{equation}
until $\mathrm{PEB}_k(\hat{\mathbf{u}}_k)\le{E}_k$; a candidate
whose $\mathbf{J}_k$ fails the singularity test after \eqref{eq:peb} has
$\mathrm{PEB}_k=\infty$, and ties are broken by the largest
$\mathrm{tr}(\mathbf{J}_k)$. By Lemma~\ref{lem:fim}, rule
\eqref{eq:greedy_loc} prefers an \ac{AP} with a reasonable link that
views the \ac{UE} from a direction the cluster does not yet cover, so
it builds clusters that surround the \ac{UE}, the geometry that
maximizes the cumulative curvature. The stage is well defined:

\begin{proposition}[Monotonicity]\label{prop:monotone}
Adding an \ac{AP} to a localization cluster never increases the
position error bound \eqref{eq:peb}.
\end{proposition}

\textit{Proof:} Updating the weighted mean $\bar{\mathbf{v}}_k$ in
\eqref{eq:fim} shows that adding \ac{AP} $m$ to $\mathcal{C}$ changes
the Fisher information by
\begin{equation}
\begin{aligned}
\mathbf{J}_k(\mathcal{C}\cup\{m\})={}&\mathbf{J}_k(\mathcal{C})
+\underbrace{\Big(\frac{2\pi}{\lambda}\Big)^2\frac{\tilde{\mathcal{B}}_{mk}W_k}{W_k+\tilde{\mathcal{B}}_{mk}}
\mathbf{d}_{mk}\mathbf{d}_{mk}^{T}}_{\text{added spread}}\\
&+\underbrace{\mathcal{B}_{mk}\big(f_{mk}\hat{\mathbf{v}}_{mk}^{\perp}\hat{\mathbf{v}}_{mk}^{\perp T}
+e_{mk}\hat{\mathbf{v}}_{mk}\hat{\mathbf{v}}_{mk}^{T}\big)}_{\text{added direction and path loss}},
\end{aligned}
\label{eq:fim_update}
\end{equation}
where $W_k=\sum_{l\in\mathcal{C}}\tilde{\mathcal{B}}_{lk}$ and
$\mathbf{d}_{mk}=\hat{\mathbf{v}}_{mk}-\bar{\mathbf{v}}_k$. Both
increments are positive semidefinite, so
$\mathbf{J}_k(\mathcal{C}\cup\{m\})\succeq\mathbf{J}_k(\mathcal{C})$
and $\mathrm{tr}(\mathbf{J}_k^{-1})$ cannot increase.

Hence, Stage~2 either meets the accuracy or exhausts $\mathcal{A}_k$
(localization outage). By \eqref{eq:fim_update} and the $2\times2$ form
of \eqref{eq:peb}, each candidate costs a few scalar operations, and
the increment is largest for a strong $\tilde{\mathcal{B}}_{mk}$ whose
direction lies far from the mean, $\|\mathbf{d}_{mk}\|\gg0$.

\subsection{Stage 3: Spectral Efficiency Refinement}
\label{sec:stage3}

After Stages~1 and 2, every \ac{UE} not in outage meets its requirements, and the
remaining data and fronthaul slots can raise the total \ac{SE}. Let
$\mathcal{P}$ be the set of pairs with $l\in\mathcal{A}_k^{\mathrm{C}}$
of \eqref{eq:admissible_c} whose activation keeps every \ac{UE} at its
rate. An \ac{AP} of $\mathcal{C}_k^{\mathrm{L}}$ already forwards the
pilot of the \ac{UE}, so turning it into a data \ac{AP} costs no
additional uplink fronthaul; it only adds the downlink data stream of
the \ac{UE}, which the load limit $U_{\max}$ bounds. Any other \ac{AP}
also joins $\mathcal{C}_k^{\mathrm{L}}$, which preserves the nesting
and, by Proposition~\ref{prop:monotone}, cannot increase the \ac{PEB}.
While
$\mathcal{P}\neq\emptyset$, Stage~3 activates the pair
\begin{equation}
(l,k)^{\star}=\arg\max_{(l,k)\in\mathcal{P}}
\underbrace{\textstyle\sum_{i}\mathrm{SE}_i\big(\mathcal{C}_k^{\mathrm{C}}\cup\{l\}\big)-\sum_{i}\mathrm{SE}_i}_{\Delta_{lk}\text{: gain in total SE}},
\label{eq:stage3}
\end{equation}
and it stops when $\mathcal{P}=\emptyset$ or $\Delta_{lk}\le\eta$ for a
small threshold $\eta>0$. The threshold
reflects the diminishing returns of Lemma~\ref{lem:se}: a link that
brings less than $\eta$ is not worth its power and processing.

\subsection{Overall Algorithm and Complexity}
\label{sec:algorithm}
\begin{figure}[t]
\centering
\includegraphics[width=\columnwidth]{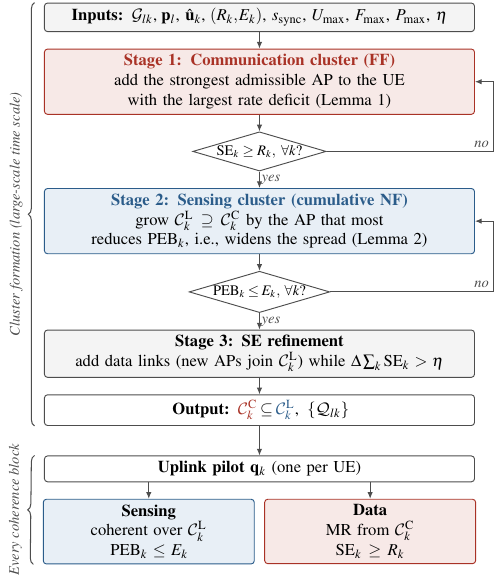}
\caption{Block diagram of the proposed dual-cluster association.
Stage~1 forms the \ac{FF} communication clusters by the link-strength
ranking of Lemma~\ref{lem:se}, Stage~2 grows the cumulative-\ac{NF}
sensing clusters by the direction-spread ranking of
Lemma~\ref{lem:fim}, and in every coherence block one uplink pilot
feeds both services.}
\label{fig:flow}
\end{figure}

Algorithm~\ref{alg:dual} summarizes the procedure, and
Fig.~\ref{fig:flow} illustrates its flow.
\begin{algorithm}[t]
\caption{QoS-Aware Dual-Cluster Association}
\label{alg:dual}
\begin{algorithmic}[1]
\Require $\{\mathcal{G}_{lk}\}$, $\{\mathbf{p}_l\}$, $\{\hat{\mathbf{u}}_k\}$,
$\{(R_k,{E}_k)\}$, $s_{\mathrm{sync}}$, $U_{\max}$, $F_{\max}$,
$P_{\max}$, $\eta$
\Ensure $\{\mathcal{C}_k^{\mathrm{C}}\}$, $\{\mathcal{C}_k^{\mathrm{L}}\}$, $\{\mathcal{Q}_{lk}\}$
\State $\mathcal{C}_k^{\mathrm{C}}\gets\emptyset$, $\mathcal{C}_k^{\mathrm{L}}\gets\emptyset$, $\forall k$
\Statex \textbf{Stage 1: Communication clusters}
\State Update $\{\mathcal{Q}_{lk}\}$ by \eqref{eq:power}, $\{\mathrm{SE}_k\}$ by \eqref{eq:sinr_cf}, and $\mathcal{K}^{\mathrm{def}}$
\While{$\mathcal{K}^{\mathrm{def}}\neq\emptyset$}
  \State Select $(k^{\star},l^{\star})$ by \eqref{eq:stage1} \Comment{largest deficit}
  \State $\mathcal{C}_{k^{\star}}^{\mathrm{C}}\gets\mathcal{C}_{k^{\star}}^{\mathrm{C}}\cup\{l^{\star}\}$, $\mathcal{C}_{k^{\star}}^{\mathrm{L}}\gets\mathcal{C}_{k^{\star}}^{\mathrm{L}}\cup\{l^{\star}\}$
  \State Update $\{\mathcal{Q}_{lk}\}$, $\{\mathrm{SE}_k\}$, and $\mathcal{K}^{\mathrm{def}}$
\EndWhile
\Statex \textbf{Stage 2: Localization clusters}
\For{$k$ in increasing order of ${E}_k$}
  \While{$\mathrm{PEB}_k(\hat{\mathbf{u}}_k)>{E}_k$
    and $\mathcal{A}_k\neq\emptyset$}
    \State Select $l^{\star}$ by \eqref{eq:greedy_loc}
    \State $\mathcal{C}_k^{\mathrm{L}}\gets
    \mathcal{C}_k^{\mathrm{L}}\cup\{l^{\star}\}$
  \EndWhile
\EndFor
\Statex \textbf{Stage 3: SE refinement}
\State Form admissible candidate set $\mathcal{P}$

\While{$\mathcal{P}\neq\emptyset$}
  \State Select $(l,k)^{\star}$ by \eqref{eq:stage3}
  \State \textbf{if} $\Delta_{lk}\le\eta$ \textbf{then break}
  \State $\mathcal{C}_k^{\mathrm{C}}\gets\mathcal{C}_k^{\mathrm{C}}\cup\{l\}$, $\mathcal{C}_k^{\mathrm{L}}\gets\mathcal{C}_k^{\mathrm{L}}\cup\{l\}$; update $\{\mathcal{Q}_{lk}\}$, $\{\mathrm{SE}_k\}$, and $\mathcal{P}$
\EndWhile
\end{algorithmic}
\end{algorithm}
The algorithm reports any rate or localization constraints still
unmet by its final association. Such failures do not prove that the
original optimization problem \eqref{eq:problem} is infeasible,
because the algorithm is heuristic and can miss feasible solutions.
Section~\ref{sec:sim} compares it with exhaustive search on small networks.
\emph{Complexity:} One evaluation of all \acp{SE} by
Lemma~\ref{lem:se} costs $\mathcal{O}(KLU_{\max})$, since each of the
$K$ \acp{UE} visits at most $LU_{\max}$ active links, and it dominates
the power update \eqref{eq:power} of the affected \ac{AP}, which costs
$\mathcal{O}(U_{\max})$. Stages~1 and 3 perform at most $LU_{\max}$
additions each; a step of Stage~1 needs one full evaluation, a step of
Stage~3 needs one full evaluation for each of its at most $KL$
candidates, since a new link changes the interference of all \acp{UE},
and Stage~2, with $\bar{L}$ the largest localization-cluster size,
compares at most $L$ candidates in each of its $K\bar{L}$ steps at cost
$\mathcal{O}(1)$ by \eqref{eq:fim_update}. Hence,
\begin{equation}
\begin{aligned}
&\underbrace{\mathcal{O}\big(KL^2U_{\max}^2\big)}_{\text{Stage 1}}
+\underbrace{\mathcal{O}\big(KL\bar{L}\big)}_{\text{Stage 2}}
+\underbrace{\mathcal{O}\big(K^2L^3U_{\max}^2\big)}_{\text{Stage 3}}\\
&\qquad=\mathcal{O}\big(K^2L^3U_{\max}^2\big),
\end{aligned}
\label{eq:complexity}
\end{equation}
which is polynomial, whereas exhaustive search requires $3^{LK}$
evaluations.

\section{Performance Analysis}
\label{sec:analysis}

This section explains why the compact communication cluster and the
wide localization cluster are the right shapes: how fast the gain of
an added \ac{AP} fades (Section~\ref{sec:an_se}), what limits the
accuracy (Section~\ref{sec:an_peb}), how many \acp{AP} a \ac{UE} needs
(Section~\ref{sec:an_out}), and what the services cost each other
(Section~\ref{sec:an_trade}).

\subsection{Communication: Diminishing Returns of Cluster Growth}
\label{sec:an_se}

By Lemma~\ref{lem:se}, \ac{AP} $l$ contributes the amplitude
$x_{lk}=\sqrt{\mathcal{Q}_{lk}\Gamma_{lk}}$ to the signal of \ac{UE} $k$. Let
the \acp{AP} of $\mathcal{C}_k^{\mathrm{C}}$ be ordered as Stage~1 adds
them, $x_{(1)k}\ge x_{(2)k}\ge\cdots$, and let
$S_{mk}=\sum_{j=1}^{m}x_{(j)k}$.

\begin{proposition}[Diminishing Returns]\label{prop:se}
Let \ac{AP} $l$ join $\mathcal{C}_k^{\mathrm{C}}$ as its $(m+1)$-th
\ac{AP}, with the powers set by \eqref{eq:power}. Then the \ac{SE} of
\ac{UE} $k$ grows by at most
\begin{equation}
\Delta\mathrm{SE}_k\le\frac{\mathrm{T}_d}{\mathrm{T}_c}\bigg[
2\log_2\!\Big(1+\underbrace{\frac{x_{(m+1)k}}{S_{mk}}}_{\text{new / accumulated}}\Big)
+\log_2\underbrace{\frac{1}{1-\mathrm{sh}_{lk}}}_{\text{freed interference}}\bigg],
\label{eq:se_gain}
\end{equation}
where $\mathrm{sh}_{lk}=I_{lk}/\mathcal{Y}_k\in[0,1)$ is the share of the
interference $I_{lk}=\sum_{i\in\mathcal{D}_l}\mathcal{Q}_{li}\mathcal{G}_{lk}\mathcal{X}_{lk,i}$
of \ac{AP} $l$ in the denominator $\mathcal{Y}_k$ of \eqref{eq:sinr_cf}
before the addition; $\mathrm{sh}_{lk}=0$ if \ac{AP} $l$ served no \ac{UE}
before or if the powers of its other links are kept fixed.
\end{proposition}

\textit{Proof:} Under \eqref{eq:power}, only \ac{AP} $l$ re-splits its
budget, so the existing amplitudes of \ac{UE} $k$ are unchanged and the
numerator of \eqref{eq:sinr_cf} grows from $NS_{mk}^2$ to
$N(S_{mk}+x_{(m+1)k})^2$. The denominator loses at most the old
interference of \ac{AP} $l$, so
$\mathcal{Y}_k'\ge\mathcal{Y}_k-I_{lk}=(1-\mathrm{sh}_{lk})\mathcal{Y}_k$. If
$\mathrm{SINR}_k'\le\mathrm{SINR}_k$, then $\Delta\mathrm{SE}_k\le0$ and
\eqref{eq:se_gain} holds trivially. Otherwise,
\begin{equation}
\begin{aligned}
\frac{1+\mathrm{SINR}_k'}{1+\mathrm{SINR}_k}&\le\frac{\mathrm{SINR}_k'}{\mathrm{SINR}_k}
\le\frac{N(S_{mk}+x_{(m+1)k})^2}{NS_{mk}^2}\cdot\frac{\mathcal{Y}_k}{\mathcal{Y}_k'}\\
&\le\frac{\big(1+x_{(m+1)k}/S_{mk}\big)^2}{1-\mathrm{sh}_{lk}},
\end{aligned}
\label{eq:se_gain_proof}
\end{equation}
where the first step uses $\mathrm{SINR}_k'>\mathrm{SINR}_k$. Taking
$\frac{\mathrm{T}_d}{\mathrm{T}_c}\log_2(\cdot)$ gives \eqref{eq:se_gain}.

\begin{remark}
The first term of \eqref{eq:se_gain} depends only on the strength of
the new \ac{AP} relative to the cluster, which shrinks with every
strongest-first addition: an \ac{AP} ten times weaker adds at most
$2\log_2(1.1)\approx0.28$~bit/s/Hz through its signal. The second term
is small when \ac{AP} $l$ is a minor interferer, as distant \acp{AP}
typically are. This justifies the compact communication cluster and
the threshold $\eta$.
\end{remark}

\subsection{Localization: What Limits the Accuracy of a Cluster}
\label{sec:an_peb}

Let $\mathrm{snr}_{lk}=\mathrm{T}_pp_k\mathcal{G}_{lk}/((\kR+1)s_{\mathrm{rx}}^2)$ be the
pilot \ac{SNR} of the scattered component at \ac{AP} $l$ and
$\bar{\theta}_{lk}$ the angle of $\hat{\mathbf{v}}_{lk}$ in the global
frame.

\begin{proposition}[Per-AP Ceiling and Accuracy Floor]\label{prop:peb}
For a localization cluster $\mathcal{C}$ of $n$ \acp{AP}, (i) the
information contributed by any single \ac{AP} is capped,
\begin{equation}
\begin{aligned}
\mathcal{B}_{lk}&=2\kR N\,\underbrace{\frac{\mathrm{snr}_{lk}}{1+\mathrm{snr}_{lk}}}_{\text{saturates at }1},\\
\tilde{\mathcal{B}}_{lk}&<\tilde{\mathcal{B}}_{\infty}\triangleq
\frac{2\kR N}{1+2\kR Ns_{\mathrm{sync}}^2}
\le\min\Big\{\underbrace{2\kR N}_{\text{multipath}},\,
\underbrace{1/s_{\mathrm{sync}}^2}_{\text{sync}}\Big\},
\end{aligned}
\label{eq:ceiling}
\end{equation}
and (ii) for any geometry, the accuracy obeys the floor
\begin{equation}
\mathrm{PEB}_k\ge\frac{\lambda}{\pi\sqrt{\underbrace{\tilde{\mathcal{B}}_{\infty}}_{\text{per-AP cap}}\,\underbrace{n}_{\text{APs}}\,(1+\varsigma_k)}},
\label{eq:peb_floor}
\end{equation}
where
$\varsigma_k=\big(\frac{\lambda}{2\pi}\big)^2\sum_{l\in\mathcal{C}}
\mathcal{B}_{lk}(f_{lk}+e_{lk})/(\tilde{\mathcal{B}}_{\infty}n)$ collects the
per-\ac{AP} direction and path-loss terms.
\end{proposition}

\textit{Proof:} Part (i) follows by inserting $\mathcal{V}_k^2$ and
$s_{\mathrm{obs},lk}^2$ from \eqref{eq:loc_obs}--\eqref{eq:cov_loc} into
\eqref{eq:weights}, and from $\tilde{\mathcal{B}}_{lk}$ in
\eqref{eq:sync_schur} being increasing in $\mathcal{B}_{lk}<2\kR N$. For
part (ii), the weighted mean $\bar{\mathbf{v}}_k$ minimizes
$\sum_l\tilde{\mathcal{B}}_{lk}\|\hat{\mathbf{v}}_{lk}-\mathbf{c}\|^2$ over
$\mathbf{c}$; choosing $\mathbf{c}=\mathbf{0}$ and using
$\|\hat{\mathbf{v}}_{lk}\|=\|\hat{\mathbf{v}}_{lk}^{\perp}\|=1$ in
\eqref{eq:fim} gives
\begin{equation}
\begin{aligned}
\mathrm{tr}(\mathbf{J}_k)&\le\Big(\frac{2\pi}{\lambda}\Big)^2
\sum_{l\in\mathcal{C}}\tilde{\mathcal{B}}_{lk}+\sum_{l\in\mathcal{C}}\mathcal{B}_{lk}(f_{lk}+e_{lk})\\
&<\Big(\frac{2\pi}{\lambda}\Big)^2\tilde{\mathcal{B}}_{\infty}n(1+\varsigma_k).
\end{aligned}
\label{eq:trace_bound}
\end{equation}
For the eigenvalues $\lambda_{1,2}$ of $\mathbf{J}_k$,
$\mathrm{tr}(\mathbf{J}_k^{-1})=\lambda_1^{-1}+\lambda_2^{-1}\ge
4/(\lambda_1+\lambda_2)=4/\mathrm{tr}(\mathbf{J}_k)$, which with
\eqref{eq:trace_bound} yields \eqref{eq:peb_floor}.

The residual $\varsigma_k$ is small for compact \acp{AP}. Since
$r_{lk}\ge Z(D_{\mathrm{AP}})=(N-1)^2\lambda/2$,
$\mathrm{snr}_{lk}/(1+\mathrm{snr}_{lk})<1$, and
$\mathcal{B}_{lk}/\tilde{\mathcal{B}}_{\infty}<1+2\kR Ns_{\mathrm{sync}}^2$,
inserting \eqref{eq:weights} into $\varsigma_k$ gives
\begin{equation}
\varsigma_k<\big(1+2\kR Ns_{\mathrm{sync}}^2\big)\bigg[
\underbrace{\frac{N+1}{12(N-1)^3}}_{\text{direction}}
+\underbrace{\frac{\lambda^2\alpha^2(\kR+2)}{16\pi^2\kR\,Z(D_{\mathrm{AP}})^2}}_{\text{path loss}}\bigg],
\label{eq:vs_bound}
\end{equation}
whose first term is $4.2\times10^{-4}$ for $N=16$. The inter-\ac{AP}
phases thus dominate the position information, and \acp{AP} with
$\mathrm{snr}_{lk}\gg1$ operate at the ceiling $\tilde{\mathcal{B}}_{\infty}$,
where the accuracy takes a simple form.

\begin{theorem}[Accuracy Law]\label{thm:law}
If every \ac{AP} of $\mathcal{C}$ operates at the ceiling,
$\tilde{\mathcal{B}}_{lk}=\tilde{\mathcal{B}}_{\infty}$, and $\varsigma_k$ is
neglected, the position error bound is
\begin{equation}
\begin{aligned}
\mathrm{PEB}_k&=\frac{\lambda}{\pi\sqrt{\tilde{\mathcal{B}}_{\infty}\,
\underbrace{n\,G_k}_{\text{effective APs}}}},\\
G_k&=\frac{1-|z_2|^2-2|z_1|^2+2\,\mathrm{Re}\{z_2z_1^{*2}\}}{1-|z_1|^2},
\end{aligned}
\label{eq:peb_law}
\end{equation}
where $z_m=\frac{1}{n}\sum_{l\in\mathcal{C}}e^{jm\bar{\theta}_{lk}}$ are the
circular moments of the directions, and the geometric diversity
$G_k\in[0,1]$ equals one when the directions are balanced around the
\ac{UE} ($z_1=z_2=0$) and zero when they collapse onto a line, with
$G_k=0$ also for identical directions, $|z_1|=1$. For $G_k=0$, the
inter-\ac{AP} phases carry information along one axis only, and the exact
\ac{PEB} is set by the small per-\ac{AP} terms that the law neglects.
\end{theorem}

\textit{Proof:} With equal weights, \eqref{eq:fim} reduces to
$\mathbf{J}_k=(2\pi/\lambda)^2\tilde{\mathcal{B}}_{\infty}\mathbf{S}_k$,
where $\mathbf{S}_k=\sum_l(\hat{\mathbf{v}}_{lk}-\bar{\mathbf{v}}_k)
(\hat{\mathbf{v}}_{lk}-\bar{\mathbf{v}}_k)^{T}$ and
$\bar{\mathbf{v}}_k=[\mathrm{Re}\{z_1\},\mathrm{Im}\{z_1\}]^{T}$. Writing
$\hat{\mathbf{v}}_{lk}\hat{\mathbf{v}}_{lk}^{T}$ through the double angle
$2\bar{\theta}_{lk}$ gives the scatter matrix in terms of the circular
moments,
\begin{equation}
\frac{\mathbf{S}_k}{n}=\frac{1}{2}
\underbrace{\begin{bmatrix}1+\mathrm{Re}\{z_2\}&\mathrm{Im}\{z_2\}\\
\mathrm{Im}\{z_2\}&1-\mathrm{Re}\{z_2\}\end{bmatrix}}_{\text{spread of the directions}}
-\underbrace{\bar{\mathbf{v}}_k\bar{\mathbf{v}}_k^{T}}_{\text{mean direction}},
\label{eq:scatter}
\end{equation}
whose trace and determinant are
\begin{equation}
\begin{aligned}
\frac{\mathrm{tr}(\mathbf{S}_k)}{n}&=1-|z_1|^2,\\
\frac{\det(\mathbf{S}_k)}{n^2}&=\frac{1}{4}\big(1-|z_2|^2-2|z_1|^2+2\,\mathrm{Re}\{z_2z_1^{*2}\}\big).
\end{aligned}
\label{eq:trdet}
\end{equation}
Hence $\mathrm{tr}(\mathbf{S}_k^{-1})=\mathrm{tr}(\mathbf{S}_k)/\det(\mathbf{S}_k)
=4/(nG_k)$, and \eqref{eq:peb} gives
$\mathrm{PEB}_k^2=(\lambda/2\pi)^2\,4/(\tilde{\mathcal{B}}_{\infty}nG_k)$,
which is \eqref{eq:peb_law}. Finally, $G_k\le1$ follows from
$\mathrm{tr}(\mathbf{S}_k^{-1})\ge4/\mathrm{tr}(\mathbf{S}_k)\ge4/n$.

\begin{remark}
Theorem~\ref{thm:law} carries the main message of this paper. By
\eqref{eq:ceiling}, no \ac{AP} can be made arbitrarily informative:
more pilot power saturates at the multipath ceiling $2\kR N$, as
the scattered energy grows with the signal, and synchronization caps
it at $1/s_{\mathrm{sync}}^2$. The accuracy then improves only through
$nG_k$, by adding \acp{AP} and surrounding the \ac{UE} more evenly,
which is why the localization cluster must be large and Stage~2 favors
\acp{AP} that widen the spread. The law is optimistic for unsaturated
links, $\tilde{\mathcal{B}}_{lk}<\tilde{\mathcal{B}}_{\infty}$, and pessimistic
for nearly collinear directions, where the neglected per-\ac{AP} terms
take over, so the algorithm always uses the exact \ac{PEB}
\eqref{eq:peb}.
\end{remark}

The value of the cumulative \ac{NF} follows by comparison with
non-coherent operation, in which the first term of \eqref{eq:fim}
vanishes.

\begin{corollary}[Coherent Gain]\label{cor:coh}
Coherent operation increases the position information by the factor
\begin{equation}
\frac{\mathrm{tr}(\mathbf{J}_k^{\mathrm{coh}})}{\mathrm{tr}(\mathbf{J}_k^{\mathrm{nc}})}
=1+\frac{\overbrace{(2\pi/\lambda)^2\textstyle\sum_{l}\tilde{\mathcal{B}}_{lk}
\|\hat{\mathbf{v}}_{lk}-\bar{\mathbf{v}}_k\|^2}^{\text{cumulative curvature}}}
{\underbrace{\textstyle\sum_{l}\mathcal{B}_{lk}(f_{lk}+e_{lk})}_{\text{per-AP direction + path loss}}}.
\label{eq:coh_gain}
\end{equation}
\end{corollary}

\begin{remark}\label{rem:coh}
Since $f_{lk}$ and $e_{lk}$ decay as $1/r_{lk}^2$ while the numerator
scales with $(2\pi/\lambda)^2$, the factor \eqref{eq:coh_gain} grows as
$(r_{lk}/\lambda)^2$. In the saturated regime of
Theorem~\ref{thm:law}, its numerator is
$(2\pi/\lambda)^2\tilde{\mathcal{B}}_{\infty}n(1-|z_1|^2)$ by
\eqref{eq:trdet}, so \eqref{eq:coh_gain} becomes
$1+(1-|z_1|^2)/\varsigma_k$. By \eqref{eq:vs_bound}, a well-spread
cluster ($|z_1|\to0$) of $16$-antenna \acp{AP} with ideal
synchronization thus gains more than three orders of magnitude over
non-coherent processing, and imperfect synchronization reduces this
guaranteed gain by at most the factor $1+2\kR Ns_{\mathrm{sync}}^2$.
\end{remark}

\subsection{Minimum Cluster Size and Localization Outage}
\label{sec:an_out}

A \ac{UE} is in localization outage if $\mathrm{PEB}_k>{E}_k$.
Squaring \eqref{eq:peb_law} turns the accuracy requirement into a
requirement on the effective number of \acp{AP}:
\begin{equation}
\mathrm{PEB}_k\le{E}
\iff
nG_k\ge d_{{E}},
\qquad
d_{{E}}=\underbrace{\frac{1}{\tilde{\mathcal{B}}_{\infty}}}_{\text{per-AP cap}}
\;\cdot\;\underbrace{\Big(\frac{\lambda}{\pi{E}}\Big)^2}_{\text{target }{E}}.
\label{eq:d_eps}
\end{equation}

\begin{proposition}[Minimum Cluster Size and Outage]\label{prop:out}
(i) For any geometry, a cluster with $n(1+\varsigma_k)<d_{{E}}$
cannot meet the accuracy ${E}$, so every cluster that meets it has
at least $n_{\min}({E})\approx\lceil d_{{E}}\rceil$ \acp{AP}.
This condition is necessary but not sufficient: the cluster must also
satisfy $nG_k\ge d_{{E}}$ in the saturated regime, and more
\acp{AP} are needed when the geometry is poor or the links are
unsaturated. (ii) If the \acp{AP} form a homogeneous Poisson point
process and the cluster consists of the $n$ nearest \acp{AP} in the
saturated regime of Theorem~\ref{thm:law}, the outage probability is
\begin{equation}
P_{\mathrm{out}}(n,{E})=\Pr\big\{\underbrace{nG_n}_{\text{effective APs}}<\underbrace{d_{{E}}}_{\text{required APs}}\big\},
\label{eq:pout}
\end{equation}
where $G_n$ is the geometric diversity of $n$ independent directions
uniformly distributed over $[0,2\pi)$.
\end{proposition}

\textit{Proof:} Part (i) follows by setting $\mathrm{PEB}_k\le{E}$
in \eqref{eq:peb_floor}. Part (ii) follows from \eqref{eq:d_eps} and
the isotropy of the Poisson point process, whose points have
independent, uniformly distributed angles regardless of their
distances.

\begin{remark}
While the nearest \acp{AP} are saturated, \eqref{eq:pout} depends only
on $n$ and $d_{{E}}$, not on the \ac{AP} density, and is
evaluated by sampling $n$ random angles. Since
$d_{{E}}\propto{E}^{-2}$, halving the target quadruples the
minimum cluster; Stage~2, which selects better-spread \acp{AP} than the
nearest ones, attains an outage below \eqref{eq:pout}.
\end{remark}

\subsection{Communication--Localization Trade-Off}
\label{sec:an_trade}

The two services interact through the pilot, which both use, and
through the fronthaul, which both consume.

\begin{proposition}[Pilot and Fronthaul Trade-Off]\label{prop:trade}
(i) \emph{Pilot:} the \ac{PEB}, written $\mathrm{PEB}_k(\mathrm{T}_p)$ for
pilot length $\mathrm{T}_p$, is non-increasing in $\mathrm{T}_p$, and a pilot
longer than $\mathrm{T}_p=K$ improves it by at most
\begin{equation}
\frac{\mathrm{PEB}_k(K)}{\mathrm{PEB}_k(\infty)}\le
\underbrace{1+\frac{1}{\min_{l\in\mathcal{C}_k^{\mathrm{L}}}\mathrm{snr}_{lk}(K)}}_{\text{set by the weakest AP}},
\label{eq:pilot_gain}
\end{equation}
while it reduces the pre-log factor $\mathrm{T}_d/\mathrm{T}_c$ of every \ac{UE}
linearly. (ii) \emph{Fronthaul:} if each \ac{AP} can forward the
$N\mathrm{T}_p$ pilot samples of at most $F_{\max}$ \acp{UE} per coherence
block, the number of \acp{UE} that can be located simultaneously with
accuracy ${E}$ is at most
\begin{equation}
K_{{E}}\le\frac{\overbrace{LF_{\max}}^{\text{forwarding slots}}}{\underbrace{n_{\min}({E})}_{\text{slots per UE}}}
\approx LF_{\max}\,\tilde{\mathcal{B}}_{\infty}\Big(\frac{\pi{E}}{\lambda}\Big)^2 .
\label{eq:k_eps}
\end{equation}
\end{proposition}

\textit{Proof:} (i) Since $\mathrm{snr}_{lk}\propto\mathrm{T}_p$, every term
of \eqref{eq:fim} grows with $\mathrm{T}_p$, and by \eqref{eq:ceiling} its
growth beyond $\mathrm{T}_p=K$ is bounded per \ac{AP}:
\begin{equation}
\begin{aligned}
\frac{\tilde{\mathcal{B}}_{lk}(\infty)}{\tilde{\mathcal{B}}_{lk}(K)}&\le
\frac{\mathcal{B}_{lk}(\infty)}{\mathcal{B}_{lk}(K)}=1+\frac{1}{\mathrm{snr}_{lk}(K)},\\
\frac{\mathcal{B}_{lk}e_{lk}(\infty)}{\mathcal{B}_{lk}e_{lk}(K)}&\le\Big(1+\frac{1}{\mathrm{snr}_{lk}(K)}\Big)^2,
\end{aligned}
\label{eq:pilot_ratio}
\end{equation}
where the second bound follows from writing
$\mathcal{B}_{lk}e_{lk}=\mathcal{B}_{lk}\frac{\alpha^2}{4r_{lk}^2}+\frac{N\alpha^2}{r_{lk}^2}\big(\frac{\mathrm{snr}_{lk}}{1+\mathrm{snr}_{lk}}\big)^2$
with \eqref{eq:weights}. Since the first term of \eqref{eq:fim} is a
Schur complement, it is monotone and homogeneous in the weights, so
$\mathbf{J}_k(\infty)\preceq(1+1/\min_l\mathrm{snr}_{lk}(K))^2\,
\mathbf{J}_k(K)$, which gives \eqref{eq:pilot_gain}. (ii) Every
located \ac{UE} occupies at least $n_{\min}({E})$ forwarding
slots, and each \ac{AP} offers $F_{\max}$:
\begin{equation}
K_{{E}}\,n_{\min}({E})\le
\sum_{k}|\mathcal{C}_k^{\mathrm{L}}|=\sum_{l\in\mathcal{L}}|\mathcal{F}_l|\le LF_{\max},
\label{eq:slots}
\end{equation}
and $n_{\min}({E})\approx d_{{E}}$ from \eqref{eq:d_eps}
gives \eqref{eq:k_eps}.

\begin{remark}
The bound \eqref{eq:pilot_gain} is set by the weakest \ac{AP}, whereas
the accuracy is dominated by strong, saturated \acp{AP} with
$\mathrm{snr}_{lk}\gg1$, so the actual gain of a longer pilot is much
smaller (Section~\ref{sec:sim}): the shortest pilot $\mathrm{T}_p=K$
suffices for both services. By \eqref{eq:k_eps}, each
positioning-critical \ac{UE} occupies $n_{\min}({E})$ forwarding
slots, so their number scales with ${E}^2$, and this fronthaul is
unavailable to other \acp{UE}: the trade-off that the association of
Section~\ref{sec:proposed} navigates.
\end{remark}
\section{Simulation Results}
\label{sec:sim}

Table~\ref{tab:sim} summarizes the simulation parameters. The \acp{AP}
are distributed uniformly over a wrap-around area, with all \ac{UE}--\ac{AP}
distances exceeding the single-\ac{AP} Rayleigh distance
$Z(D_{\mathrm{AP}})=9.6$~m. The three \ac{QoS} profiles, listed in
Table~\ref{tab:qos}, are assigned cyclically. Results are obtained by taking the average over $10$--$40$
network layouts, with $20$ layouts used for the load experiment and for the results in
Table~\ref{tab:compare}. Shaded regions, where shown, indicate the $95\%$ confidence intervals. We consider four benchmarks and one ablation: \emph{B1}, a localization-seeded benchmark that sends data from all
\acp{AP} of the localization clusters of Algorithm~\ref{alg:dual},
subject to the $U_{\max}$ load constraint; \emph{B2}/\emph{B3},
user-centric clusters of the $8$/$4$ strongest \acp{AP}
\cite{buzzi2017usercentric,bjornson2020scalable}, subject to
$U_{\max}$; \emph{B4}, Algorithm~\ref{alg:dual} with non-coherent
localization ($s_{\mathrm{sync}}\!\to\!\infty$) in Stage~2; and a
strongest-first ablation of Algorithm~\ref{alg:dual} that replaces
\eqref{eq:greedy_loc} in Stage~2 by link-strength ranking. In B4 and
the ablation, Stages~1 and 3, which select the communication clusters,
are unchanged, so only the localization clusters differ.
% Full-width Figure 3: three analytical panels across one row.
\begin{figure*}[!t]
\centering
\subfloat[]{\includegraphics[width=0.24\textwidth]{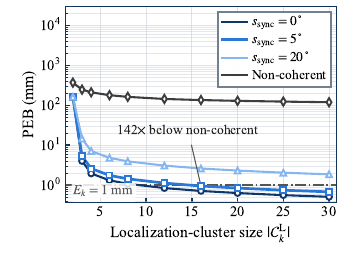}\label{fig:3b}}\hfill
\subfloat[]{\includegraphics[width=0.24\textwidth]{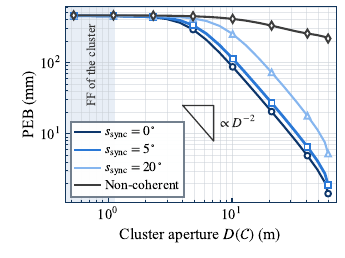}\label{fig:3c}}\hfill
\subfloat[]{\includegraphics[width=0.24\textwidth]{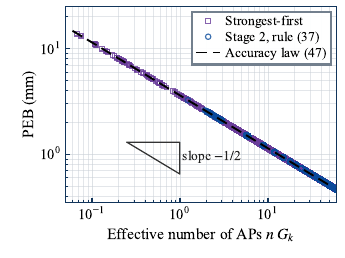}\label{fig:3f}}\hfill
\subfloat[]{\includegraphics[width=0.24\textwidth]{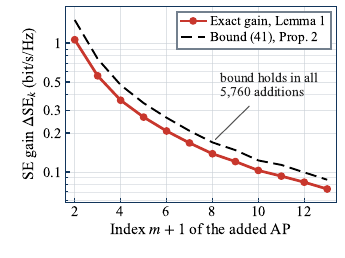}\label{fig:4a}}
\caption{Analytical validation and cumulative near-field scaling.
(a)~Position error bound (PEB) versus the localization-cluster size for
coherent processing with $s_{\mathrm{sync}}=0^\circ$, $5^\circ$, and
$20^\circ$ and for non-coherent processing: Lemma~\ref{lem:fim} (lines)
compared with the exact spherical-wave model (markers). (b)~PEB versus
the cluster aperture $D(\mathcal{C})$ for the same four cases, with the
cluster far-field region shaded. (c)~PEB versus effective geometric
diversity $nG_k$ for strongest-first and Stage-2 clusters, together with
the accuracy law~\eqref{eq:peb_law}. (d)~Incremental \ac{SE} gain of the
$(m+1)$-th \ac{AP} (exact, Lemma~\ref{lem:se}) and the upper
bound~\eqref{eq:se_gain} of Proposition~\ref{prop:se}.}
\label{fig:sim1}
\end{figure*}

\begin{table*}[!t]
\centering
\caption{Simulation Parameters}
\label{tab:sim}
\footnotesize
\setlength{\tabcolsep}{4.5pt}
\renewcommand{\arraystretch}{1.05}
\begin{tabular}{@{}ll|ll|ll@{}}
\toprule
Parameter & Value & Parameter & Value & Parameter & Value\\
\midrule
Carrier $f_c$, wavelength $\lambda$ & $3.5$~GHz, $8.57$~cm &
Bandwidth, noise $s_{\mathrm{rx}}^2$ & $20$~MHz, $-94$~dBm &
Block $\mathrm{T}_c$, pilot $\mathrm{T}_p$ & $200$, $K$\\
\acp{AP} $L$, antennas $N$ & $100$, $16$ ($d=\lambda/2$) &
Path loss $\mathcal{G}_0$ (1~m), $\alpha$ & $-30.5$~dB, $3.67$ &
Sync error $s_{\mathrm{sync}}$ & $5^\circ$\\
$D_{\mathrm{AP}}$, $Z(D_{\mathrm{AP}})$ & $0.64$~m, $9.6$~m &
Rician factor $\kR$ & $5$~dB &
$U_{\max}$, $F_{\max}$ & $8$, $12$\\
Area (wrap-around) & $200\times200$~m$^2$ &
Powers $p_k$, $P_{\max}$ & $20$, $23$~dBm &
$\upsilon$, $\eta$ & $0.5$, $0.05$~bit/s/Hz\\
\bottomrule
\end{tabular}
\end{table*}
\subsection{Validation of the Analytical Model and Scalability Analysis}
\label{sec:sim_val}

% Full-width Figure 4: four panels. Defined here (one page early) so that it
% appears at the top of the page that holds Sections VI-B and VI-C.
\begin{figure*}[!t]
\centering
\subfloat[]{\includegraphics[width=0.24\textwidth]{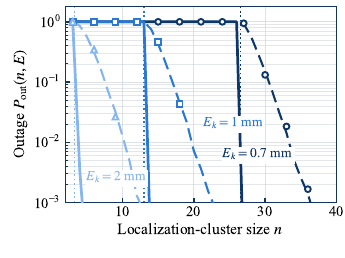}\label{fig:4d}}\hfill
\subfloat[]{\includegraphics[width=0.24\textwidth]{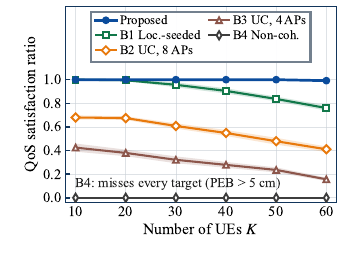}\label{fig:5a}}\hfill
\subfloat[]{\includegraphics[width=0.24\textwidth]{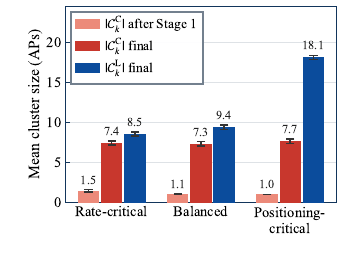}\label{fig:5b}}\hfill
\subfloat[]{\includegraphics[width=0.24\textwidth]{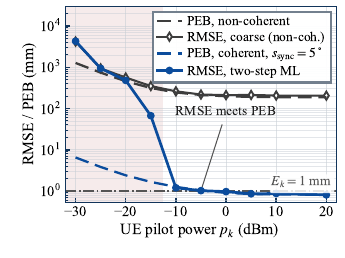}\label{fig:5c}}
\caption{Cluster feasibility and association performance.
(a)~Localization outage versus cluster size for ${E}_k=2$, $1$,
and $0.7$~mm, with the necessary-size threshold~\eqref{eq:d_eps} and
the geometry baseline~\eqref{eq:pout}. (b)~\ac{QoS} satisfaction ratio
versus the number of \acp{UE} for Algorithm~\ref{alg:dual} and the
benchmarks B1 (localization-seeded), B2/B3 (user-centric, $8$/$4$
\acp{AP}), and B4 (non-coherent). (c)~Mean cluster sizes per \ac{QoS}
profile: $|\mathcal{C}_k^{\mathrm{C}}|$ after Stage~1 and the final
$|\mathcal{C}_k^{\mathrm{C}}|$ and $|\mathcal{C}_k^{\mathrm{L}}|$.
(d)~\ac{RMSE} of the coarse non-coherent and the two-step
maximum-likelihood estimators versus the \ac{UE} pilot power, with the
coherent ($s_{\mathrm{sync}}=5^\circ$) and non-coherent \acp{PEB} of
Lemma~\ref{lem:fim}; shading denotes $\mathrm{RMSE}>2\,\mathrm{PEB}$.}
\label{fig:sim2}
\end{figure*}

\begin{table*}[!t]
\centering
\caption{Comparison of the Association Schemes at $K=60$}
\label{tab:compare}
\footnotesize
\setlength{\tabcolsep}{4pt}
\renewcommand{\arraystretch}{1.05}
\begin{tabular}{@{}lcccccccc@{}}
\toprule
Scheme &
\makecell{\ac{QoS} met\\(\%)} &
\makecell{Rate outage\\(\%)} &
\makecell{Localization\\outage (\%)} &
\makecell{Mean \ac{SE}\\(bit/s/Hz)} &
\makecell{Median \ac{PEB}\\(mm)} &
\makecell{Mean\\$|\mathcal{C}_k^{\mathrm{C}}|$} &
\makecell{Mean\\$|\mathcal{C}_k^{\mathrm{L}}|$} &
\makecell{Run time\\(ms)}\\
\midrule
\textbf{Proposed (Alg.~\ref{alg:dual})}
& $\mathbf{99.2}$ & $0.8$ & $0.0$ & $2.54$
& $1.40$ & $6.80$ & $11.56$ & $1{,}392$\\

Strongest-first Stage~2
& $99.2$ & $0.8$ & $0.0$ & $2.55$
& $1.44$ & $6.81$ & $12.05$ & $1{,}368$\\

B1, localization-seeded
& $76.0$ & $24.0$ & $0.0$ & $2.60$
& $1.40$ & $10.26$ & $11.56$ & $1{,}403^{\ast}$\\

B2, user-centric, $8$ \acp{AP}
& $41.1$ & $21.8$ & $38.3$ & $2.81$
& $1.50$ & $7.65$ & $7.65$ & $9$\\

B3, user-centric, $4$ \acp{AP}
& $15.7$ & $25.6$ & $61.9$ & $2.66$
& $2.75$ & $3.97$ & $3.97$ & $9$\\

B4, non-coherent
& $0.0$ & $0.8$ & $100$ & $2.32$
& $246$ & $5.84$ & $20.00$ & $360$\\
\bottomrule
\multicolumn{9}{@{}l}{\scriptsize
$^{\ast}$Includes Algorithm~\ref{alg:dual},
whose localization clusters initialize B1.
Run times: Python, one core of an Intel Core i5-13420H.}\\
\end{tabular}
\end{table*}

The \ac{SE} from Lemma~\ref{lem:se}, obtained by evaluating the moments
in \eqref{eq:se}, differs from direct Monte Carlo evaluation by
$0.04\%$ on average (largest discrepancy $3.6\%$), with $91\%$ of the
evaluated points within their $95\%$ confidence intervals (not shown
for brevity); the closed form thus accurately represents the assumed
channel and precoding model. Fig.~\ref{fig:3b} shows the
\ac{PEB} versus the localization-cluster size for coherent processing
with $s_{\mathrm{sync}}=0^\circ$, $5^\circ$, and $20^\circ$ and for
non-coherent processing, comparing Lemma~\ref{lem:fim} (lines) with a
spherical-wave calculation that uses the exact antenna-to-\ac{UE}
distances of Section~\ref{sec:channel} (markers). The relative
difference is below $0.5\%$ for the tested cluster sizes and $0.05\%$
from six \acp{AP} onward, which confirms that retaining the
inter-\ac{AP} distance phases while using the per-\ac{AP} \ac{FF}
approximation is accurate in the studied regime. For two \acp{AP}, the
phase-only information is rank-deficient ($G_k=0$), whereas additional
angular diversity makes coherent localization substantially more
accurate; at $16$ \acp{AP}, the simulated coherent \ac{PEB} is over two
orders of magnitude lower than its non-coherent counterpart.

Fig.~\ref{fig:3c} shows the \ac{PEB} of an $8$-\ac{AP} cluster
as a function of its aperture $D(\mathcal{C})$, for coherent processing
with $s_{\mathrm{sync}}=0^\circ$, $5^\circ$, and $20^\circ$ and for
non-coherent processing; the shaded region marks apertures for which
the \ac{UE} lies in the \ac{FF} of the cluster itself. There, all four
curves nearly coincide, because the phase differences carry almost no
curvature. As the aperture grows, the three coherent curves decrease
approximately as $D^{-2}$ for the examined geometry, while the
non-coherent curve improves by only about a factor of two.
Synchronization error does not change this trend: it shifts the
coherent curves upward by roughly the per-\ac{AP} ceiling factor
$\sqrt{1+2\kR Ns_{\mathrm{sync}}^2}$ of \eqref{eq:ceiling}, about $1.3$
at $5^\circ$ and $3.7$ at $20^\circ$, so even a $20^\circ$ error keeps
the coherent cluster far more accurate than non-coherent processing.
The curvature term in \eqref{eq:curvature} grows quadratically with
the aperture, but its localization benefit is governed by the
directional spread in Lemma~\ref{lem:fim}, so the observed $D^{-2}$
trend should not be interpreted as universal.
Fig.~\ref{fig:3f} tests the stronger prediction of
Theorem~\ref{thm:law}: when the per-\ac{AP} information weights
approach their ceiling and the small per-\ac{AP} terms are neglected,
$\mathrm{PEB}_k\propto(nG_k)^{-1/2}$. Both strongest-first and
geometry-aware clusters follow this scaling in the reported
experiments; Stage~2 achieves greater directional diversity by
minimizing the updated PEB in \eqref{eq:greedy_loc}.

A second experiment, omitted due to space constraints, places $8$
\acp{AP} evenly on a ring of radius $30$~m and moves the \ac{UE} from
its center outward: inside the ring, the directions are balanced
($G_k\approx1$) and the \ac{PEB} stays at the floor
\eqref{eq:peb_floor}, whereas outside it, the directions collapse onto
a line ($G_k\to0$) and the \ac{PEB} grows by more than three orders of
magnitude. A large aperture is therefore not sufficient by itself: the
\acp{AP} must also surround the \ac{UE}.

Fig.~\ref{fig:4a} shows the \ac{SE} gain of the $(m+1)$-th \ac{AP}
added to a communication cluster, strongest first, together with the
bound \eqref{eq:se_gain} of Proposition~\ref{prop:se}. The gain
declines from about $1$ to below $0.07$~bit/s/Hz by the thirteenth
\ac{AP}, and the bound holds for all $5{,}760$ tested additions.

\subsection{Cluster Sizing and Resource Trade-Offs}
\label{sec:sim_laws}

Fig.~\ref{fig:4d} tests Proposition~\ref{prop:out}. Under the
saturated-link approximation, \eqref{eq:d_eps} gives
$d_{E}\simeq3.25$, $13.0$, and $26.5$ for ${E}_k=2$, $1$, and $0.7$~mm, respectively. These thresholds are necessary cluster sizes, up to the small
per-\ac{AP} correction in Proposition~\ref{prop:out}. They are not
sufficient, because the actual outage also depends on the geometric
diversity $G_k$ and on unsaturated link weights. Stage~2 approaches
these thresholds more closely than strongest-first selection because
its update \eqref{eq:greedy_loc} targets the greatest \ac{PEB}
reduction, consistent with the positive-semidefinite information
increment established in Proposition~\ref{prop:monotone}. The
$d_{E}\propto{E}^{-2}$ scaling gives a continuous threshold
$d_{E}\simeq52$ for a $0.5$~mm target (before integer rounding and
finite-SNR corrections). By \eqref{eq:k_eps}, the $LF_{\max}=1200$
forwarding slots impose approximate upper bounds of $85$ and $300$
simultaneously localized \acp{UE} at $1$ and $2$~mm, respectively;
these are capacity bounds, not achieved loads.

Proposition~\ref{prop:trade} explains why increasing
the pilot is an inefficient substitute for more diverse \acp{AP}
in this saturated regime: at $K=20$, increasing $\mathrm{T}_p$ from
$K$ to $8K$ improves the median \ac{PEB} by only $0.04\%$ while
the \ac{SE} pre-log falls to $(\mathrm{T}_c-8K)/(\mathrm{T}_c-K)=0.22$
of its original value (not shown for brevity).

\subsection{QoS-Aware Association and Practical Localization}
\label{sec:sim_alg}

Fig.~\ref{fig:5a} shows the \ac{QoS} satisfaction ratio, i.e.,
the fraction of \acp{UE} that meet both their rate and accuracy
targets, versus the number of \acp{UE} for the proposed and the
benchmark algorithms. The three profiles of Table~\ref{tab:qos} are
assigned cyclically, so each \ac{UE} must meet the two targets of its
own profile. The results show that Algorithm~\ref{alg:dual} maintains
both \ac{QoS} requirements for at least $99\%$ of \acp{UE} through
$K=60$. At that load, Table~\ref{tab:compare} reports $99.2\%$
satisfaction, compared with $76.0\%$ for the
localization-seeded B1 baseline. Attempting to use localization \acp{AP} also for downlink data
in B1 increases the pressure on the $U_{\max}$ budget and
multiuser interference in the SINR of Lemma~\ref{lem:se}. The fixed-size strongest-link clusters B2 and B3 cannot adapt to the
saturated-regime geometry criterion $nG_k\ge d_{E}$
from Theorem~\ref{thm:law} and incur localization
outages of $38.3\%$ and $61.9\%$. Their higher mean \ac{SE} does
not indicate a feasible \ac{QoS} trade-off because many \acp{UE}
violate the rate or accuracy constraint. Non-coherent B4 loses
the inter-\ac{AP} phase term of Lemma~\ref{lem:fim} and fails all
localization targets. Importantly, strongest-first Stage~2 also
achieves $99.2\%$ satisfaction, but uses $723$ rather than $694$
forwarding slots; the benefit of \eqref{eq:greedy_loc} is therefore
mainly fronthaul efficiency, not a higher satisfaction ratio in this experiment.

The profile-dependent cluster sizes in Fig.~\ref{fig:5b} explain
this behavior. After Stage~1, the average number of data
\acp{AP} per \ac{UE} is only $1.0$--$1.5$, i.e., most \acp{UE} meet
their rate threshold with one or two \acp{AP}. Stage~2 increases the
average localization-cluster size to $3.2$, $4.0$, and $14.0$ \acp{AP}
for the rate-critical, balanced, and positioning-critical profiles,
respectively, reflecting the accuracy requirement in
\eqref{eq:d_eps}. Stage~3 subsequently adds data links while
preserving the nested-cluster constraint; the final localization
clusters contain on average about $8.5$, $9.4$, and $18.1$ \acp{AP},
versus about $7.5$ data \acp{AP}. Thus, stricter
positioning requirements widen the sensing cluster without
forcing a commensurate increase in data-serving \acp{AP}.

Finally, Fig.~\ref{fig:5c} tests whether the information bound
is operationally approachable. A coarse non-coherent position
estimate resolves the phase ambiguities discussed after
\eqref{eq:loc_obs}; subsequent coherent maximum-likelihood
refinement approaches the \ac{PEB} from Lemma~\ref{lem:fim} for a
$23$-\ac{AP} cluster from about $-10$~dBm onward, whereas the
coarse estimator remains far less accurate. Algorithmic
optimality is not claimed: over $200$ small networks, exhaustive
search identifies $193$ feasible layouts, and Algorithm~\ref{alg:dual}
finds a feasible solution in $91.7\%$ of them while attaining
$95.9\%$ of the optimal sum \ac{SE} on average (worst $68.0\%$)
on the subset of feasible layouts where it returns a feasible
association.
The measured runtime is $1.4$~s for $L=100$, $K=60$; this
large-scale association update is separate from per-block signaling
and does not establish a tighter complexity bound than Section~IV-E.
Robustness tests with $2$~m and $5$~m per-axis
coarse-position errors yield $98.6\%$ and $96.1\%$ satisfaction,
respectively.
\section{Conclusion}
\label{sec:conclusion}
This paper demonstrated that phase-coherent distributed \acp{AP}
can exploit a cumulative \ac{NF} for localization while
individually operating in the \ac{FF}. The proposed dual-cluster
architecture serves both communication and positioning through
one uplink pilot, with closed-form \ac{SE} and \ac{PEB} analysis
revealing the distinct roles of link strength and geometric
diversity. The \ac{QoS}-aware association achieved $99.2\%$
joint satisfaction at full load, compared with $76.0\%$
for the localization-seeded baseline. Future work will
address mobility, practical synchronization, and
nonideal fronthaul.

\balance
\bibliographystyle{IEEEtran}
\bibliography{ref}

\end{document}